\documentclass{aa} % [draft]  [referee]
\usepackage[varg]{txfonts}
\usepackage{xcolor} % Remove before publication

\usepackage{natbib}
\bibpunct{(}{)}{;}{a}{}{,} % to follow the A&A style

\usepackage{longtable}

\usepackage{amssymb, amsmath}
\allowdisplaybreaks % to allow page breaks in align or equation env.

\usepackage{wasysym}

\usepackage{siunitx}
\DeclareSIUnit\erg{erg}
\DeclareSIUnit\year{yr}
\DeclareSIUnit\au{au}

\definecolor{snsgreen}{rgb}{0.0, 0.620, 0.451}

\graphicspath{{./fig/}}
\def\msun{M_\odot}

\def\sigmas0{\Sigma_\mathrm{s,0}}

\usepackage{hyperref}
\hypersetup{pdfauthor=R. Burn et al., pdftitle=Compositional Budgets of Planetary Populations I., colorlinks=true, urlcolor=blue, linkcolor=blue, citecolor=blue}

\title{From protoplanetary disks to the elemental diversity of planets}
\subtitle{I. The imprint of amorphous carbon release on disk compositional evolution}
\titlerunning{From disks to elemental diversity of planets I. The imprint of carbon release on disk evolution}

\author{Remo Burn\inst{\ref{oca},\ref{mpia}}, Thomas Henning\inst{\ref{mpia}}, Hubert Klahr\inst{\ref{mpia}}, \and Alessandro Morbidelli\inst{\ref{oca},\ref{paris}}}
\authorrunning{R.~Burn et al.}

\institute{
	Laboratoire Lagrange, UMR7293, Universit\'e C\^ote d’Azur, CNRS, Observatoire de la C\^ote d’Azur, Bouldervard de l’Observatoire, 06304, Nice Cedex 4, France\\
    \email{remo.burn@oca.eu}
    \label{oca}
    \and
	Max Planck Institute for Astronomy, Königstuhl 17, 69117 Heidelberg, Germany\label{mpia}
	\and
	Coll\'ege de France, CNRS, PSL Univ., Sorbonne Univ., Paris, 75014, France\label{paris}
}

\date{Received DD MMM YYYY / Accepted DD MMM YYYY}

\abstract
{Carbon is a key tracer of planet formation pathways and a fundamental requirement for carbon-based life. In the ISM, about half of the carbon budget is locked in a refractory phase that is not readily released from solids. Even when thermal destruction (pyrolysis) occurs, it may not fully volatilize carbon and can leave an even more refractory residue. This would imply the survival of solid carbon at high temperatures in disks, inconsistent with the inner Solar System. JWST observations of protoplanetary disks instead commonly reveal abundant warm gas phase hydrocarbons. If released, the refractory carbon reservoir can naturally explain inner disks with C/O$>$1.}
{We study the conservative scenario of amorphous carbon that is not thermally destroyed. Instead, we investigate carbon release via gas--grain chemical reactions (chemisputtering) while also introducing a comprehensive model of gas and solid compositional tracking for future planet formation studies.}
{We implemented the compositional evolution of gas and solids in a viscous disk: Solids are treated with the two-population dust model; phase changes are solved explicitly and a physical limit to the maximum diffusive flux is imposed. Chemisputtering reactions of amorphous carbon with hydrogen and water vapor are included, together with a simple infall prescription to probe the earliest disk stages.}
{The model conserves species mass and the diffusion flux limiter modifies surface density profiles across sublimation fronts. Without infall, chemisputtering is confined to the innermost fractions of an au, producing, at most, short initial bursts of released carbon that are not observable in evolved systems. The carbon destruction front lies inward of 1\,au which would over-enrich the inner Solar System in carbon. With inner disk infall, significant carbon depletion is achieved and released hydrocarbons can diffuse outward, remaining in the gas phase for longer due to the irreversible nature of the process and aiding at obtaining C/O ratios up to 1.5. However, the latest stages are typically dominated by the most volatile species, with CO bringing the C/O back to unity.}
{The results hint at a hot inner disk as the melting pot for carbon release explaining at the same time the Solar System chondrites' carbon depletion. A very high C/O ratio in disk as hinted at by JWST observations is challenging to achieve, especially around colder M dwarfs. A base composition more favorable to thermal destruction, inclusion of additional destruction mechanisms, or a likely more mixed makeup, would also allow colder disks to match observational constraints.}


\begin{document}
\maketitle
\section{Introduction}
\label{sec:intro}
Exoplanet science has now entered the atmospheric characterization era, enabled by JWST and ground-based, high-spectral-resolution observations \citep{Espinoza2025,Feinstein2025}. These measurements can be used to infer atmospheric abundances, which shed light on the formation pathways of exoplanets \citep{Mordasini2016,Molliere2022}. Interpreting them requires models of planet formation that consistently link stellar composition and disk evolution to planetary bulk and atmospheric abundances.

Earlier studies used a static state of the disk to determine planetesimal compositions for accretion by planets \citep{Oberg2011a,Marboeuf2014,Thiabaud2014,Turrini2021,Pacetti2022}. More recent models include dynamic transport processes such as pebble drift and gas diffusion, coupled to phase changes of volatile species \citep{Cuzzi2004,Ciesla2006,Eistrup2016,Booth2017,Schneider2021,Mah2023}, as well as chemical reactions \citep{Cridland2017,Booth2019,Eistrup2022,Molyarova2025,Sellek2025,Pacetti2025,Pacetti2026}. Another complication, which we will address in a companion paper (Paper II, Polman et al., submitted), is entrapment of other, more volatile species \citep{Ligterink2024,Williams2025a}, e.g. CO$_2$, in the icy water matrix, as indicated by laboratory \citep{Simon2019,Simon2023,Minissale2022,Kipfer2024} and observational studies \citep{Bergner2024a,Bergner2026}. These processes can significantly alter disk composition evolution over time \citep{Mah2023} and thus also planetary compositions \citep{Cridland2019a}. Coupling such a model to planet formation then allows for prediction of planetary elemental abundances as a function of input stellar properties, which is the overarching goal of this series of papers.

In this work, we address a central requirement of all compositional planet formation models: the pathway of carbon from the  interstellar medium (ISM) to planets. Observations of the warm ISM reveal a carbon deficit \citep[e.g.][]{Henning1998,Whittet2003}, which can be understood if 40-60\,\% of carbon (depending on the adopted reference ISM abundance) is locked in a refractory (i.e. not easily released by sublimation) reservoir. Its composition is likely in a form of hydrogenated amorphous carbon \citep[e.g.][]{Pendleton1994,Pendleton2002,Pendleton2025,Schnaiter1999,Jager2006,Jager2009,Jager2011} with mixed aliphatic and aromatic bonds. Aromatic forms are likely dominating the budget \citep{Pendleton2025} and polycyclic aromatic hydrocarbons are constrained to make up at least 5-10\,\% of the carbon \citet{Whittet2003}.

Further constraints can be obtained from primordial Solar System objects, such as comets or interplanetary dust particles, which indicate a mixture of (in increasing order of volatility) \textit{graphitic carbon}, \textit{amorphous (hydro-)carbon}, and CHON organic material containing H, O, and N \citet{Pollack1994,Fomenkova1994,Gail2017}. CHON material is often compared to terrestrial kerogen and is broadly similar to the insoluble organic matter (IOM) found in primitive meteorites. Structurally, it is a complex macromolecular organic phase with both \textit{aliphatic} and \textit{aromatic} parts, including PAH-like units \citep[see][for a recent review]{Bergin2026}. Compared to graphitic or amorphous carbon, the bonds between C and other elements in CHON material are generally easier to break thermally than C–C bonds, making CHON-like material the least refractory of these carbonaceous species.

With only two comets studied in detail, their carbon mixture may neither represent the initial carbon reservoir nor the broader population \citep[but see][who argue for significant inheritance from the ISM in 67P/Churyumov-Gerasimenko]{Hanni2022}. In contrast, more precise and reliable data on the carbon budget can be obtained for the inner Solar System: the Earth is depleted in C/Si by a factor of 150 to \SI{8.5e4} (using the estimates of \citealp{Binkert2023}, with the major uncertainty being the carbon content in the Earth’s core; see also the introduction in \citealp{Okamoto2024}). However, this may largely be attributed to devolatilization during differentiation (core formation) of large planetesimals, as evidenced by the difference in carbon content between iron meteorite parent bodies (estimated factor 1000 depletion) and ordinary and enstatite chondrites (measured factor 5--10) \citep{Hirschmann2021}. The implication would be that the Earth formed from differentiated, large planetesimals with little contamination from undifferentiated material.

Nevertheless, we argue that disk models must reproduce at least the carbon depletion observed in undifferentiated inner Solar System material (chondrites). One way to reach this level of depletion is to start with a sufficiently high abundance of CHON carbon, in agreement with comet Halley data \citep{Fomenkova1994}, and assume its thermal destruction at a \textit{soot line} \citep[concept introduced by][for PAH destruction, now generally used for the transition of carbon to the gas phase]{Kress2010} at 400 to 500\,K \citep{Bergin2015,Li2021a}, corresponding to the removal of kerogen-like material. For the concept of a soot line to make sense for the depletion of the inner Solar System, the released carbon from CHON complexes needs to fully enter the gas phase.

However, there could be a fundamental issue with this assumption. Laboratory experiments indicate that thermal processing of complex extraterrestrial organics does not simply turn all carbon into gas. \citet{Nakano2003} found that their cometary-analog organic material left a refractory residue during heating, with the least volatile fraction of the residue only being released between 500 and 600\,K. Even more significantly, using real meteoritic samples, \citet{Sephton2004} found about half of the carbon in the Murchison carbonaceous chondrite to be resilient to destruction via both H$_2$- and H$_2$O-pyrolysis at 793\,K, with the resilient residue made of aromatic compounds. Together, these studies suggest that upon heating, organic carbon is progressively depleted in H, N, and O and evolves toward a more aromatic, and later more graphitic, carbon-rich residue rather than being fully gasified at low temperature; in the limit, this residue may approach the highly refractory behavior of amorphous carbon. This motivates studying the release and destruction of amorphous carbon in a realistic disk model.

Recently, several works have addressed the carbon deficit of the Earth, for example \citet{Okamoto2024}, via destruction of carbon grains in the upper disk through photolysis (destruction by FUV radiation) and reactions with gaseous oxygen atoms \citep[see also][]{Finocchi1997}, assuming amorphous hydrocarbons as the carbon phase. Similarly, \citet{Binkert2023} and \citet{Klarmann2018} investigated photolysis and thermal destruction of various compounds coupled to dust transport models. Similar to the earlier work by \citet{Gail2017} (also using oxidation but with OH, as well as pyrolysis, i.e. destruction by heat), \citet{Klarmann2018} and \citet{Binkert2023} reported that it is challenging to reach Earth-like carbon contents without an additional heating mechanism, while \citet{Okamoto2024} found more positive results with combined photolysis and oxidation due to assuming smaller dust sizes and a ceasing supply from the outer disk, effectively allowing carbon depletion in the later stages of disk evolution -- a mechanism already proposed by \citet{Klarmann2018}. Most recently, \citet{Vaikundaraman2025}, using a dust evolution and vertical mixing model, found carbon depletion timescales at 1\,au via photolysis, around 100\,kyr, which would compete against replenishment by material drifting in from farther out, usually occurring on a shorter timescale.

In addition to their included direct photolysis by encounter of carbon with high-energy photons, the upper layers in the disk might also enable ion-induced erosion of carbon grains covered in ices \citep{Sabri2015,Chuang2023}. Another mechanism might be via the same process that forms chondrules in the disk \citep{Gail2017}. Chondrule production is not solved, but the recent work of \citet{Woitke2024} promisingly links this process to a disk model that includes the hot, early stage of the disk due to infalling material. Indeed, motivated by the silicate sublimation line as a potential planetesimal formation site, \citet{Morbidelli2022} suggested an infalling scenario with a decretion disk for early planetesimal formation and ultimately the Solar System architecture. These works further justify exploring the earliest stages of disk evolution.

Finally, Solar System carbon depletion can be connected to observations of inner gas in protoplanetary disks with infrared spectroscopy. C released from refractory solids is transferred to the gas phase, where it might contribute to the hydrocarbon-rich compositions observed in some disks with JWST and Spitzer \citep{Pascucci2009,Tabone2023,Kanwar2024,Arabhavi2024,Colmenares2024,Volz2026}. Importantly, some observed compositions might require C/O$>1$ in the gas phase \citep{Colmenares2024,Arabhavi2025,Kanwar2026} and thus cannot be explained by processing of CO. Instead, they could be related to the release of refractory carbon \citep[suggested in][]{Tabone2023,Arabhavi2024,Colmenares2024}, or oxygen depletion \citep[commonly invoked, see e.g.][]{Kanwar2026}. The observations hint at a preference for high C/O around low-mass stars, with only a single Solar-mass case showing carbon-rich chemistry so far \citep{Colmenares2024}. Motivated by that discovery, \citet{Colmenares2024} argued that observations might trace a stellar accretion-rate dependence rather than one on stellar mass, with either vertical mixing becoming more important at lower accretion rates or low accretion rates tracing a late stage of disk evolution. Such a time-dependence is further supported by observations of the more evolved Upper Scorpius disks \citep{Xie2026}. Indeed, \citet{Houge2025a} propose that the irreversible thermal destruction of organic carbon at the soot line can transfer carbon to the outer gas reservoir, which is then accreted on longer timescales than H$_2$O providing a combined oxygen-depletion and carbon-enhancement pathway to high C/O.

Combined, the constraints from terrestrial planet formation and protoplanetary disk infrared observations strongly motivate further investigation into the pathways of carbon through disks. The removal of amorphous carbon may be impossible with thermal sublimation alone due to its high thermal destruction temperature ($\sim$1200\,K). Therefore, we investigate in this work the conservative scenario that the refractory part of the carbon budget is present purely as amorphous carbon, either because it was initially inherited in large amounts or because it remains as residue after thermal destruction and transformation of more volatile carbon. Due to its high sublimation temperature, amorphous carbon in fully graphitic form will first react with gaseous constituents before thermally sublimating. We ask whether, in a realistic global disk transport model, refractory amorphous carbon can be released via chemisputtering reactions to a distance that matches the chondritic depletion, and whether the released carbon can be present in hydrocarbons at an amount and for a duration observable by JWST. This extends the discussion in \citet{Borderies2025}, who investigated dust evolution during star formation with chemisputtering reactions removing amorphous carbon from grains. These reactions differ from the oxidation reactions included by \citet{Okamoto2024}, as the assumed yield is controlled by collision rates rather than activation temperature, and in addition to a reaction involving oxygen (C(s)+H$_2$O), there are also possibilities for carbon to react with hydrogen atoms or molecules \citep{Lenzuni1995}. The same reactions as used in our approach were also used by \citet{Borderies2025}, who performed a timescale analysis for the potential destruction of grains in protoplanetary disks and found a short destruction time only at 1400\,K, but a promising long tail toward colder temperatures.

A failed reproduction of the chondritic carbon depletion would rule out chemisputtering reactions as the sole relevant carbon depletion process and pose a challenge for reaching high depletion levels. A negative result with respect to the hydrocarbon-rich phase of disks would point to a more volatile phase as the origin of the observed carbon in disks, supporting the general existence of a significant reservoir of readily released species in disks. A positive result, however, would provide an alternative for the release of CHON-like organics \citep{Houge2025a}, in better agreement with the observed incomplete vaporization in laboratory studies.

This investigation will also be important for the carbon budget and the carbon-to-oxygen ratio in exoplanets. To this aim, the secondary goal of the paper is to introduce our compositional disk model, which is in line with the goal of this series of papers (see Paper II, for models including planet formation): to advance global models of planet formation toward predicting exoplanet and atmospheric elemental budgets on the population level. We thus start with a detailed introduction of the model for reference in subsequent works (Sect. \ref{sec:methods}) before applying it to standard disks, as well as disks including chemisputtering reactions, and finally combining it with a simple infall prescription suggested for the origin of the Solar System.

\section{Methods}
\label{sec:methods}
\subsection{Gas disk}
\subsubsection{Global evolution}
The gas disk in this work follows the classical viscous evolution equation, described by the following form:
\begin{equation}
    \begin{split}
     \frac{d\, \Sigma_{\rm g}}{dt} =  
     & \frac{3}{r} \frac{d}{dr} \left(\sqrt{r} \frac{d}{dr} ( \nu \Sigma_{\rm g} ) \right) -\dot{\Sigma}_{\rm g,P,int} -\dot{\Sigma}_{\rm g,P,ext} \\
    & +\dot{\Sigma}_{\rm g,infall} - \dot{\Sigma}_{\rm g, cond}\,.
    \end{split}
    \label{eq:gas_evo}
\end{equation}

Here, we use the radial coordinate $r$ measured in distance to the central star; the surface density of the sum of all gaseous species $\Sigma_{\rm g}$; the isothermal sound speed $c_{\rm s} = \sqrt{\frac{k_{\rm B} T}{\bar{\mu} m_{\rm H}}}$ and the scale height of the gaseous disk $H = \frac{c_{\rm s}}{\Omega_{\rm K}}$ with Boltzmann constant $k_{\rm B}$, disk temperature (vertically isothermal) $T$, and mean molecular weight $1/\bar{\mu} = \sum_X f_x/\mu_X$ for each species $X$ with concentration $f_X$ (measured in mass) and molecular weight $\mu_X$ (in atomic mass units $m_{\rm H}$, such that the molecular mass in gram is $m_X =  \mu_X m_{\rm H}$ ). Further, we use the \citet{Shakura1973} $\alpha$ to parameterize viscosity $\nu = \alpha H^2 \Omega_{\rm K} = \alpha c_{\rm s}^2/\Omega_{\rm K}$; the Keplerian orbital velocity $\Omega_{\rm K} = \sqrt{\frac{G M_{\star}}{r^3}}$; and sink terms for external and internal photoevaporation $\dot{\Sigma}_{\rm g,P,int}$ and $\dot{\Sigma}_{\rm g,P,ext}$, respectively. Since Eq. \eqref{eq:gas_evo} is formally a diffusion equation with second radial derivatives, the timescale on which transport in the disk happens is $t_{\nu} \simeq \frac{R^2}{\nu}$.
%; a sink term for gas accretion onto planets $\dot{\Sigma}_{\rm g,planet}$ extracted evenly over a zone extending from one Hill radius within the planets' periastron to one Hill radius exterior to the their apastron \citep{Emsenhuber2020a} with a smoothing of the edges over one $H$.

In some simulations, we are including infalling material from the environment. The exact form of $\dot{\Sigma}_{\rm g, infall}$ is discussed in Sect. \ref{sec:infall}.

The last term in Eq. \eqref{eq:gas_evo}, $\dot{\Sigma}_{\rm g, cond} = \sum_X \dot{\Sigma}_X$, encapsulates both sublimation and condensation of all species from, respectively onto, solid grains. Thus, it can be both positive (for condensation by our definition) or negative. We will discuss its expression in Section \ref{sec:subli} and note that for numerical reasons, it is included in a separate, explicit operation from the implicit diffusion solver.

Photoevaporation is split into an internal contribution driven by the X-ray luminosity of the star $L_{\rm X-ray}$ (following the prescriptions of \citealp{Picogna2019,Picogna2021,Ercolano2021}, implementation in \citealp{Burn2022}) and an external one controlled by the local far-ultraviolet field strength $\mathcal{F}_{\rm FUV}$ measured in terms of the interstellar field strength $G_0$ (following \citealp{Haworth2018}, with implementation by \citealp{Weder2023}).

\subsubsection{Disk temperature}
\label{sec:temperature}
In this work, an approach without feedbacks of composition and dust evolution is used to obtain the disk temperature $T$ (see Sect. \ref{sec:limitations}). We estimate the (Rosseland mean) opacity $\kappa_{\rm R}$ from the gas H/He surface density assuming 1\% of dust relative to H/He using a modified version of the opacities from \citet{Bell1994}, where we used an exponent of -18 instead of -24 for the regime in which metal grains evaporate, while keeping the onset of the metal evaporation in temperature and pressure space equal by adjusting the prefactors. Further, the smoothing order to the next higher temperature regime is reduced for a more smooth transition. These modifications were necessitated due to a thermal instability developing at the location of metal sublimation, which is not the focus of this study and would probably not be present in a higher dimensional disk.

With this opacity the disk midplane temperature can be estimated as in the standard literature \citep{Nakamoto1994,Dullemond2013} from viscous and irradiation heating by the star
\begin{equation}
T^4 = T_{\rm ext}^4 + \frac{1}{4\sigma_{\rm SB}}\left( \frac{3 \kappa_{\rm R}\Sigma_{\rm g}}{4} + \frac{1}{\kappa_{\rm P} \Sigma_{\rm g}} \right) \dot{E}_{\rm visc} + \left( 1+ \frac{1}{\kappa_{\rm P} \Sigma_{\rm g}}\right) \dot{E}_{\rm infall}\,,
\label{eq:T_update}
\end{equation}
where $\sigma_{\rm SB}$ is the Stefan-Boltzmann constant and $\dot{E}_{\rm visc} = (9/4) \Omega_{\rm K} \Sigma_{{\rm g}} \alpha c_{\rm s}^2$, is the energy released by viscous shear in a Keplerian disk. Infalling material (Sect. \ref{sec:infall}) can heat the disk surface due to shocks, therefore a different prefactor is required compared to midplane heating effects. The disk is further heated by the external contribution \citep{Hueso2005}
\begin{equation}
T_{\rm ext}^4 = T_{\rm cloud}^4 + T_{\rm irr}^4+ T_{\star}^4 \left[ \frac{2}{3 \pi} \left(\frac{R_{\star}}{r}\right)^3 + \frac{1}{2} \left(\frac{R_\star}{r}\right)^2 \frac{H}{r} \left(9/7 - 1 \right)\right] \,,
\end{equation}
where the disk flaring angle was fixed to 9/7 \citep{Chiang1997}, $T_{\rm cloud}=\SI{10}{\kelvin}$ is the background temperature, and
\begin{equation}
T_{\rm irr}^4 = \frac{L_\star}{16 \pi r^2 \sigma_{\rm SB}} \exp^{-\tau_{\rm mid}}\,,
\end{equation}
is the direct irradiation term propagated through the midplane (i.e. $\tau_{\rm mid} = \int \rho_{\rm g,mid} \kappa_{\rm R} dr$). The stellar properties (temperature $T_\star$, radius $R_\star$, and luminosity $L_\star$) are taken from the evolution tracks of \citet{Baraffe2015} but we add a fraction of the accretion power as luminosity following \citet{Schib2025} as $L_\star = L_{\star{\rm , Baraffe}} + \frac{1}{12} \frac{G M_\star \dot{M}_{\rm acc}}{2 R_\star}$, which leads to an increase in temperature of $T_\star^4 = T_{\star{\rm , Baraffe}}^4 + \frac{G M_\star \dot{M}_{\rm acc}}{96 \pi R_\star^3 \sigma_{\rm SB}}$.
To avoid unphysically rapid changes in temperature, for example caused by fast condensation of gas and thus a decrease in viscous heating, we estimate the timescale on which the temperature evolves by comparing the heat capacity change due to a change in temperature of $\Delta T$ to the local heating rate as $\tau_{\rm heat} = C_{\rm P} \Sigma_{\rm g} \Delta T/(\dot{E}_{\rm visc}+\dot{E}_{\rm infall}+\sigma_{\rm SB} T_{\rm ext}^4)$
and use it for both cooling and heating and exponentially relax the temperature to the new equilibrium solution. For disks which do not show surface density oscillations, the values of $\Delta T$ remain small and disks are essential in thermal equilibrium at all times.

\subsubsection{Infall}
\label{sec:infall}
In order to investigate warmer disks as they should occur during the earlier stages of disk evolution, a prescription for infalling material onto the inner disk is used following \citet{Marschall2023} and \citet{Morbidelli2022}. The disk-integrated mass infall rate is parametrized as an exponential decay as
\begin{equation}
	\dot{M}_{\rm infall}(t) = \dot{M}_0 \exp\left(-t/\tau_{\rm inf} \right)\,,
\end{equation} 
with $\dot{M}_0$ and $\tau_{\rm inf}$ as parameters (Sect. \ref{sec:initial_conditions}). Their explorable range is limited by the assumption of a constant central stellar mass in the code (Sect. \ref{sec:limitations}).

The material is radially distributed assuming the collapse of an isothermal, spherical cloud to a Keplerian disk following \citet{Hueso2005} as \citep[see][for the discretized version on a polar grid]{Morbidelli2022}
\begin{equation}
	\dot{\Sigma}_{\rm g,infall}(r) \propto \frac{\dot{M}_{\rm infall}}{R_{\rm C}}\left(\frac{r}{R_{\rm C}}\right)^{-3/2} \left(1-\sqrt{\frac{r}{R_{\rm C}}}\right)^{-1/2}\,,
\end{equation}
where $R_{\rm C}$ is the centrifugal radius which depends on the initial angular momentum budget of the collapsing cloud -- and in practice on whether there is angular momentum loss. Here, we use values of 3.5\,au \citep[a factor 10 larger than][for a Solar mass star]{Morbidelli2022}. For numerical efficiency, we decrease the infall rate in the 50 innermost radial bins by an exponential reduction. The overall $\dot{\Sigma}_{\rm g,infall}(r)$ is finally normalized to exactly sum to $\dot{M}_{\rm inf}(t)$ at each timestep.

In our approach, we do not only use an effect of infall onto the surface density of the disk, but also enhance the viscosity via an increase in $\alpha$. Here, we use an $\alpha$ which is constant in radius for simplicity. We follow the parametrization found by \citet{Kratter2010} using conditions at $R_{\rm C}$ to define a uniform $\alpha_{\rm infall}$ in radius, but varying with time. The additional viscosity is then in simplified form
\begin{equation}
	\alpha_{\rm infall} = \frac{1}{18} \left(\frac{\dot{M}_{\rm infall}(t) G}{c_{\rm s}(R_{\rm C})^3}\right)^{3/2} \left(\frac{ M_\star \Omega_{\rm K}(R_{\rm C})}{\dot{M}_{\rm infall}(t)} \right)^{1/3} \,.
\end{equation}
Here, we make the -- strong -- assumption that the turbulence driven by infall is isotropic and equal at all scales. Thus, the increase is not only used for viscous heating and gas viscous evolution, but also for radial and vertical diffusion of dust and pebbles as well as in the calculation of their relative velocities and fragmentation (Sect. \ref{sec:solid_species_evo}). With the chosen centrifugal radius, $\alpha_{\rm infall}(t=0) = \SI{1.58e-3}{}$ for the nominal infall case, which is a moderate increase over the base \SI{1e-3}{}, while only a more massive infall scenario leads to temporarily high $\alpha\sim\SI{1e-2}{}$.

For the heating of the disk surface (Sect. \ref{sec:temperature}) from infalling matter, the magnitude should be related to the final potential energy of the gas, which is also the free-fall kinetic energy of the gas for a cloud initially at rest \citep{Kimura2016a,Morbidelli2022}. Thus, we set $\dot{E}_{\rm infall}(r) = \dot{\Sigma}_{\rm g,infall}(r)  G M_{\star}/r$ and note that for a transition to Keplerian motion, half of this energy might be used instead for accelerating the gas (assumption made by \citealp{Kimura2016a}, \citealp{Morbidelli2022}, and \citealp{Schib2025}). However, the material might also be in free-fall until it shocks, then our simple maximum estimate would be correct. Practically, the choice does not have a large influence because the energy release at the disk surface is less efficient than viscous heating of the disk midplane for optically thick regions, as can be seen in Eq. \ref{eq:T_update} for large $\kappa \Sigma_{\rm g}$.

Motivated by the relatively high temperatures in the inner region, the composition of the infalling material in the gas phase is chosen to contain the initial amount of volatile species in the gas phase. This choice does not impact the results significantly as in locations where temperatures lie below the sublimation temperature, the volatile species will then condense over time at the chosen limited condensation rate (see Sect. \ref{sec:subli}). Refractory species, including refractory carbon are added to the solid phase. However, again to avoid too short timesteps, infalling refractory carbon is not added to the solids and instead to gaseous C$_2$H$_2$ in regions where the temperature exceeds 1350\,K. Experiments with this value revealed a good trade off with little influence on the results against increasing computation time if the threshold was higher. See Sect. \ref{sec:chemisputtering} for the introduction of these species.

\subsubsection{Evolution of gaseous species}
\label{sec:gas_species_evo}
For the purposes of this work, it is essential to numerically keep track of the evolution of $\Sigma_{{\rm g,} X}$, the surface density of each species $X$. The radial evolution of tracer particles in another fluid using cylindrical coordinates can be expressed by the following transport equation \citep{Gail2001,Ciesla2011}
\begin{equation}
\label{eq:gas_tracer}
\begin{split}
\frac{d\Sigma_{{\rm g,} X}}{dt} &+ \underbrace{\frac{1}{r}\frac{d}{dr}\left(r \Sigma_{{\rm g,} X} v_{\rm g} \right)}_{\text{Advection with overall gas}} \\
&- \underbrace{\frac{1}{r} \frac{d}{dr} \left(r D_X \Sigma_{\rm g} \frac{d}{dr} \left(\frac{\Sigma_{{\rm g,} X}}{\Sigma_{\rm g}}\right)\right)}_{\text{Diffusion due to concentration gradient}} = \underbrace{L}_{\text{sinks \& sources}}
\end{split}
\end{equation}
where the diffusion coefficient for gases is assumed to be
\begin{equation}
D_X = \nu = \alpha c_s^2/ \Omega_{\rm K}\,.
\end{equation}
Since concentration gradients can become large, we introduced a physical limit to the maximum flux detailed in Appendix \ref{app:flux_limiter_method} and it's significant impact on the local profile is discussed in Appendix \ref{app:flux_limiter}. Further, we point out that the approach is not generally equivalent to solving multiple Pringle-like surface density evolution equations \eqref{eq:gas_evo}, as demonstrated in Appendix \ref{app:tracer_equiv}.

In Eq. \eqref{eq:gas_tracer}, $L$ includes all sinks and sources present in Eq. \eqref{eq:gas_evo}. For all sink terms, except those related to infall and $\dot{\Sigma}_{\rm g, cond}$ (discussed in Sect. \ref{sec:subli}), they are scaled by the concentration of the species $\Sigma_{{\rm g, }X}/\Sigma_{{\rm g}}$. This approach implies no fractionation during planet gas accretion or losses due to winds and is discussed in Sect. \ref{sec:limitations}.

\subsection{Dust and pebbles}

\subsubsection{Evolution of solid species}
\label{sec:solid_species_evo}
To model the solid grains, we use a modified version of the two-population model introduced by \citet{Birnstiel2012}. With this approach, the dust size distribution is approximated by including two size bins, one for small dust $s_0$ and one for larger pebbles $s_1$. The small dust radius is fixed at a monomer size of $s_0 = \SI{0.1}{\micro\meter}$ while the radius of the larger grains is obtained from the Epstein regime\footnote{That is, for mean free paths larger than the size of the particle, see also \citealp{Burn2019} for a discussion of the different regimes.} Stokes number
\begin{equation}
	\mathrm{St} = \frac{\pi s \rho_{\rm s}}{2 \Sigma_{\rm g}},
\end{equation}
where $\rho_{\rm s}$ is the bulk density of an individual grain,
at which they drift or fragment with a prefactor to match representative sizes \citep[see e.g.][for a review]{Birnstiel2016}
\begin{equation}
\mathrm{St}_1 = \mathrm{min}\left[ f_f \frac{1}{3\alpha_t} \frac{v_\mathrm{frag}^2}{c_s^2}, f_d \frac{\Sigma_{\rm d} v_\mathrm{K}^2}{\Sigma_{\rm g} c_s^2} \bigg|\frac{d \ln P}{d \ln r}\bigg|^{-1} \right]\,,
\label{eq:pebble_size}
\end{equation}
where the two terms over which the minimum is taken are the fragmentation and drift limited cases respectively. Here, $P$ is the total gas pressure, $\Sigma_{\rm d}$ is the total surface density of dust and pebbles, $v_{\rm K} = \sqrt{\frac{G M_\star}{r}}$ is the Keplerian velocity, $\alpha_t \simeq \alpha$ is a parameter to characterize the turbulence level on small scales relevant for relative particle velocities, $v_{\rm frag} \sim \SI{2}{\meter\per\second}$ is the velocity at which a collision of equal-sized particles leads to fragmentation \citep{Blum2018,Musiolik2019}. Here, we choose for simplicity a fixed grain density of \SI{1.675}{\gram\per\centi\meter\cubed} and a fragmentation velocity irrespective of the composition of the grains (see Sect. \ref{sec:limitations}). The reduction below the physical limits $f_f = 0.37$ and $f_d = 0.55$ are taken from \citet{Birnstiel2012} and chosen such that the particle flux matches the result of detailed coupled coagulation modeling \citep{Birnstiel2010}.

The motion and radial drift of particles is controlled by coupling to and drag caused by the gas which leads to particle velocities for sizes $s_0$ and $s_1$ \citep{Whipple1972,Weidenschilling1977,Adachi1976,Nakagawa1986,Garate2020}
\begin{equation}
u_{0,1} = \frac{u_\mathrm{g,red}}{1+\mathrm{St}_{0,1}^2} - \frac{2\eta v_\mathrm{K}}{\mathrm{St}_{0,1} + (\mathrm{St}_{0,1} \varrho^2)^{-1}}\,,
\label{eq:radial_drift_w_feedback}
\end{equation}
where $u_{\rm g, red}$ is the reduced gas velocity due to dust feedback \citep[see][for explicit implementation and derivation]{Garate2020,Burn2022}, $\varrho = \frac{\rho_{\rm g,mid}}{\rho_{\rm g,mid} + \rho_{\rm d,mid}}$ is a reduction for large dust to gas ratios, and $\eta = - \frac{r}{2v_\mathrm{K}^2 \rho_{\rm g,mid}} \frac{d P}{d r}$ is a non-dimensional parameter quantifying the radial gas pressure gradient. Since the two-population approach to dust evolution tracks a representative surface density of particles of all sizes, the two different particle velocities are mass averaged to get
\begin{equation}
\bar{u} = (1-f_m(r))u_0 + f_m(r) u_1\,
\end{equation}
where $f_m(r)$ is the flux-weighted mass fraction of the two sizes (such that $\Sigma_{{\rm d, }0} = (1- f_m) \Sigma_{{\rm d}}$ and $\Sigma_{{\rm d, }1} = f_m \Sigma_{{\rm d}}$ ) set to 0.97 if particle sizes are at radial location $r$ limited by drift and to 0.75 if particle sizes are limited by fragmentation. These values are again matched against size-resolved coagulation calculations \citep{Birnstiel2012}. Typically, the gas velocity is lower than $\eta v_{\rm K}$, thus particles with significant $\mathrm{St}$ will drift on a timescale $t_{\rm drift} \simeq \frac{2\eta v_{\rm K}}{\mathrm{St}} \propto \frac{\alpha_t}{v_{\rm frag}^2}$ in the fragmentation-limited regime.

To allow for tracing various solid species (listed in Table \ref{tab:species}), we numerically solve the advection-diffusion equation for the surface density $\Sigma_{{\rm d, }X}$ of each species $X$, similar to the gas tracers (Eq. \ref{eq:gas_tracer}) but with modified advection speed, in our model
\begin{equation}
\frac{d \Sigma_{{\rm d, }X}}{d t} + \frac{1}{r} \frac{\partial}{\partial r} \left( r \Sigma_{{\rm d, }X} \bar{u} \right) - \frac{1}{r} \frac{\partial}{\partial r} \left( r D_{\rm d} \Sigma_{\rm g} \frac{\partial}{\partial r}\left(\frac{\Sigma_{{\rm d, }X}}{\Sigma_{\rm g}}\right) \right) = L\,,
\label{eq:dust_evo}
\end{equation}
where the diffusion coefficient $D_{\rm d} = \alpha_{D,r} c_{\rm s}^2 / \Omega_{\rm K}$ can be estimated using $\alpha_{D,r} = \alpha$ if turbulence is driving radial diffusion similarly to angular momentum transport (which depends on the kind of turbulence). As for the gas, we include the same physically motivated radial flux limit (See Appendices \ref{app:flux_limiter_method} and \ref{app:flux_limiter}).

Here, we did not include a dependency on the Stokes number of the dust via a size-dependency of the Schmidt number \citep{Youdin2007} nor a feedback of dust density onto diffusion \citep{Hyodo2019,Ida2021}. The sink and source term $L$ includes sinks which are assumed to be distributed equally by mass to the evolution of all species, such as loss by entrainment in photoevaporative winds (following \citealp{Burn2022}, see also \citealp{Sellek2020a,Booth2021}). For full planet formation simulations (see Paper II) the sink terms also include those due to planetesimal formation, and pebble accretion. As for the gas, there can be a positive contribution to $L$, that is, a source term, due to infall of material onto the disk discussed in Sect. \ref{sec:infall}. 
%Given that magnetic winds remove most mass from regions close to the star and that \citet{Burn2022} found little entrainment already in the internally driven photoevaporative winds which emerge at larger distances to the star, we do not include a sink term for the dust due to magnetic wind removing gas mass (but see limitations in Sect. \ref{sec:limitations}).

\subsubsection{Sublimation and condensation}
\label{sec:subli}
The phase changes from solid to gaseous and vice-versa is one of the central additions to the model. They are included in the model for the molecules listed above the horizontal line in Table \ref{tab:species}. Here, we use the terminology of sublimation and condensation, which is common in the astrophysical literature. Other terms are deposition or freeze-out instead of condensation. Furthermore, the terms for the microphysical process of molecules sticking to grain surfaces is adsorption and the reverse desorption (e.g. thermal desorption corresponding to the microphysics of sublimation). Numerically, sublimation and condensation are challenging to include in a global disk model because their rates depend strongly on temperature, transitioning from long to short timescales over few numerical cells in global models. The literature on the subject is carefully reviewed in Appendix \ref{app:subli}. 
    
Under the assumption that sublimation or condensation is the only relevant process, the surface density of gas would evolve with time $t$ as an exponential decay to an equilibrium value $\Sigma_{X}^{\rm eq}$
\begin{equation}
\label{eq:subli_decay_to_equi}
\Sigma_{{\rm g, }X}(t) = \Delta \Sigma_X\exp{\left( - \gamma_{{\rm evp,cond,} X} t \right)} + \Sigma_{\rm eq}\,,
\end{equation}
where $\Delta \Sigma_{X} = \Sigma_{{\rm g, }X}(t=0) - \Sigma_{\rm eq}$ and the equilibrium value is derived in Appendix \ref{app:subli_equi_rate} to be
\begin{equation}
\label{eq:subli_equi_main}
\Sigma_{{\rm g, }X}^{\rm eq} = \frac{2\sqrt{\pi} m_{\rm X} H f_{{\rm s,}X} P_{X}^{\rm S}}{k_{\rm B} T S_{X}}\,,
\end{equation}
where $m_X = \mu_X m_{\rm H}$ is mass of a molecule of species $X$, $f_{{\rm s},X}$ is the surface fraction of the dust grains covered by molecules of species $X$, $S_{X}$ is the sticking efficiency of a gaseous molecule of species $X$ upon encountering a solid grain, and $P_{X}^{\rm S}$ is the equilibrium saturation pressure of species $X$ \citep[here following][]{Fray2009}. Saturation pressure expressions are detailed in Appendix \ref{app:saturation_pressures}. 

 The decay rate, also derived in Appendix \ref{app:subli_equi_rate}, is sensitive to the surface onto which grains can condense or be released from, as well as the gas density, and simplifies to
\begin{equation}
\gamma_{{\rm evp,cond,} X} = \frac{1}{\tau_{{\rm evp,cond,} X}} = \frac{3 S_X \Sigma_{\rm d} (1-f_m) }{4\pi s_{\rm d} \rho_{\rm d} H} \sqrt{\frac{2 k_{\rm B} T}{m_X}}\,.
\label{eq:decay_rate_condensation_evaporation}
\end{equation}
In the implementation presented here, the surface of the small particles, which is significantly larger than that of pebbles, is considered only. Practically, rates are in general either negligible or increase to extremely large values steeply with $T$, therefore, the precise rate is not of large importance.

The equations here can be used for both sublimation and condensation. Numerically, following from Eq. \eqref{eq:subli_decay_to_equi}, for a given timestep $dt$, the update to the gas surface density for time $i+1$ at location $j$ in the radial grid is calculated using the local gas surface density difference to the equilibrium value $\Delta\Sigma^i_{X,j}$. The local decay rate to the equilibrium value is limited for numerical efficiency and stability to
\begin{equation}
\label{eq:evaprate_lim}
	\gamma_{{\rm evp,cond,lim} X, j} = \min\left\{0.05\,\Omega_{{\rm K},j}, \gamma_{{\rm evp,cond,} X, j}\right\}\,,
\end{equation}
which implies a timescale of 3.2 local orbital periods, which smaller than the timescale of processes we aim to investigate.

The cells can then be updated as
\begin{align}
\Sigma_{{\rm g, }X,j}^{i+1} &= \Sigma_{{\rm g, }X,j}^{i} - \Delta \Sigma_{X,j}^i \left(1 - \exp \left(- \gamma_{{\rm evp,cond,lim,} X,j}\, dt\right)\right) \\
\Sigma_{{\rm d, }X,j}^{i+1} &= \Sigma_{{\rm d, }X,j}^{i} + \Delta \Sigma_{X,j}^i \left(1 - \exp \left(- \gamma_{{\rm evp,cond,lim,} X,j}\, dt\right)\right) \,,
\end{align}
with additional limits to the allowed change that neither the surface density of gas nor dust species can become negative.

In addition to the nominal rate limit, we tested another limit based on the incoming pebble flux, where the change per time at cell $j$ is limited to $\frac{\Sigma_{{\rm d, }X,j+1} \bar{u}_{j+1}}{H_j}$
for negative $\bar{u}$ (i.e. the usual case of pebble drift towards the star). This limit is used in \citet{Schneider2021}. It will lead to a decrease of the surface density of pebbles by $e$ over a scale height but is not affecting condensation. Without any limit to the rate, our one-dimensional approach would find steep declines in surface densities which are both likely overestimating the sharpness of icelines in realistic disks where a vertical temperature profile exists and also difficult to treat numerically (i.e. requiring a short timestep). We discuss the effect of the limits in \ref{app:limit_evaprate}.

\subsection{Chemisputtering rates}
\label{sec:chemisputtering}
\begin{figure}
    \centering
    \includegraphics[width=1\linewidth]{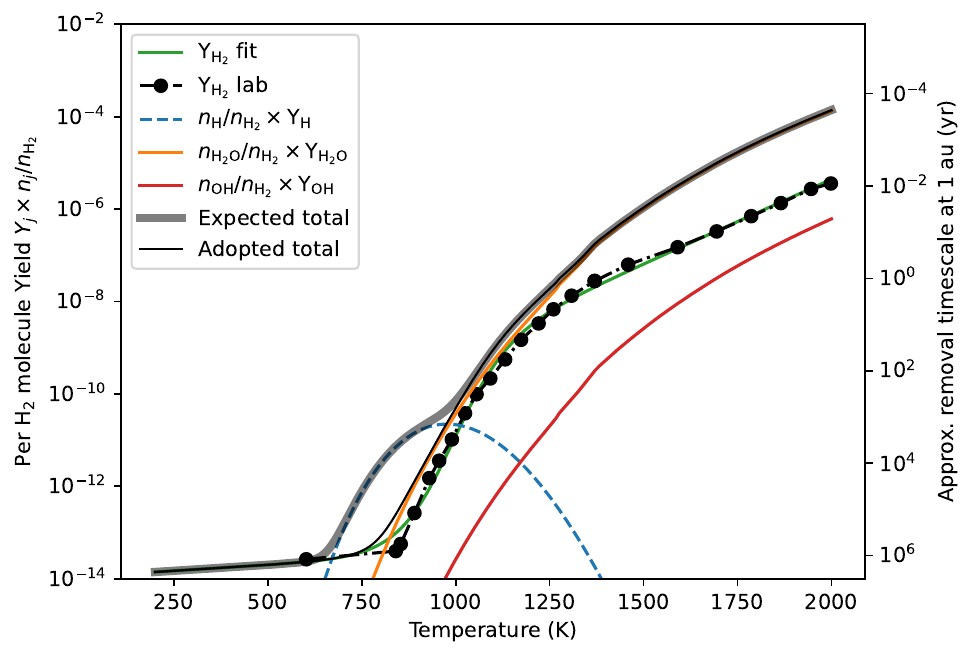}
    \caption{Comparison of chemical yields to experimental data and for different chemisputtering reactions. To account for the linear scaling with abundances by number (last term in Eq. \ref{eq:sigma_dot_chemisputt}), estimates relative to H$_2$ were calculated at typical midplane pressures for Solar elemental abundances using equilibrium chemistry with FastChem \citep{Kitzmann2024}, resulting in roughly constant $n_{\rm{H}_2\rm{O}}/n_{\rm{H}_2}\sim\SI{1e-4}{}$ and strongly T-dependent $n_{\rm{OH}}/n_{\rm{H}_2}$ and $n_{\rm{H}}/n_{\rm{H}_2}$. Rates for reactions with H and H$_2$O are from \citet{Lenzuni1995}, with H$_2$ from a fit (Eq. \ref{eq:yield_h2_fit}) to the experimental data shown in \citet{Borderies2025}, and with OH by assuming a yield of 0.2 \citep[][and references within]{Finocchi1997}.}
    \label{fig:comparison_yields_molecules_varying_abundances}
\end{figure}

In the nominal simulations, we include the reaction of amorphous refractory carbon with gaseous species. The considered reactions, called \textit{chemisputtering} reactions are those with hydrogen or water. Figure \ref{fig:comparison_yields_molecules_varying_abundances} shows the different yields of the product in the case of the reactants getting into contact (comparable to Sticking efficiencies for condensation). To compare yields with those of the abundant H$_2$, we calculate molecular abundances in equilibrium chemistry at typical disk pressures following $\log_{10} P(T) \approx 2.746 \log_{10} T - 6.317$ in the range from water ice to silicate sublimation. Abundances were obtained with FastChem \citep{Kitzmann2024} and represent midplane equilibrium chemistry results which would be modified if efficient vertical transport from the hot upper layers occurs.

Under these assumptions, atomic hydrogen abundance drops below \SI{1e-8}{} due to inefficient hydrogen dissociation at temperatures below 1000\,K\footnote{We compared FastChem H abundances against an estimate using the H$_2 \rightleftharpoons $H$ + $H equilibrium constant from \citet{Barklem2016} with agreement up to a constant offset factor $\sim2$}. The reactions of carbon with atomic hydrogen \citep[][blue dashed line in Fig. \ref{fig:comparison_yields_molecules_varying_abundances}, correcting a typo in their Eq. (24) where $\sigma$ should be 135\,K]{Lenzuni1995}, depending linearly on abundance, is thus strongly suppressed at around these temperatures but might still exceed H$_2$ and H$_2$O chemisputtering due to a much larger efficiency per atom. Given this relatively low yield at the midplane and the uncertainties associated with the midplane atomic hydrogen abundance estimate, we decided to not include midplane chemisputtering with H atoms but discuss the potential for reactions in the photosphere in Sect. \ref{sec:photosphere_discussion}.

The included reaction with water (orange line in Fig. \ref{fig:comparison_yields_molecules_varying_abundances}) follows \citet[][their Eq. (27)]{Lenzuni1995}. For the reaction with H$_2$ (green), we follow \citealp{Borderies2025} who based them on \citealp{Krakowski1970}. We read off the molecular hydrogen data from Figure 3 in \citet{Borderies2025} and fitted as
\begin{equation}
	\log_{10} Y_{{\rm H}_{2}} = ( a T - c ) + \frac{b +(d-a) T}{1+\exp(-k(T-T_{0})}\,,
	\label{eq:yield_h2_fit}
\end{equation}
with temperatures in Kelvin and $a=\SI{5.03e-4}{}$, $b=1.28$, $c=\SI{13.95}{}$, $d=\SI{3.66e-3}{}$, $k=\SI{1.37e-2}{}$, $T_{0} = \SI{978.26}{\kelvin}$. Depending on the water abundance, either of the two can dominate.

Finally, Fig. \ref{fig:comparison_yields_molecules_varying_abundances} shows the estimated efficiency of chemisputtering with OH (in that case more commonly called chemical erosion or oxidation) using a yield of 0.2 per OH atom and the abundance of OH from the aforementioned FastChem midplane estimate. The abundance is in equilibrium chemistry dominated by the equilibrium of the reaction H$ + $H$_2$O$ \rightleftharpoons $OH$ + $H$_2$ \footnote{We estimated the equilibrium using the rates in \citet[][their Table 1]{Glassgold2004} with excellent agreement for equal $n_{\rm H}/n_{{\rm H}_2}$}. This oxidation reaction is the key ingredient in the framework discussed in \citet{Duschl1996,Bauer1997,Finocchi1997,Gail2001,Gail2002,Gail2017}. Similar to chemisputtering of solid carbon with water (our approach), the sequence from H$_2$O dissociation, reaction with OH, and further processing in the gas phase leads to a net reaction of C(s)$+$H$_2$O(g)$\rightarrow$CO(g)+H$_2$(g). Both are thus chemical erosion pathways (i.e. chemisputtering) via oxidation reactions. However, the rate adopted by \citet{Lenzuni1995} and \citet{Borderies2025} is based on astrophysically motivated experiments of hot carbon phases with water vapor (see references within \citealp{Stahler1981}) and thus a more empirical, phenomenological approach without a specified chemical pathway. The likely chemistry that occurs is that of adsorbed H$_2$O at the grain surface dissociating to form a OH group which exists for a short time on the grain surface, followed by its reaction with carbon or release without reaction \citep{Olander1977}. In contrast, while there might in fact be some overlap, the framework summarized by \citet{Gail2017} prescribes in detail the chemical pathway and can thus rely on rates from combustion literature. As can be seen in Fig. \ref{fig:comparison_yields_molecules_varying_abundances}, the empirical rates exceed those via the OH channel due to the low estimated OH abundances in midplane. Thus, we include the empirical approach and do not explicitly include the reactions with OH. However, if further OH production channels were present and if the carbon reaction would be included in the chemical network, the efficiency would increase, as expected in the disk atmosphere due to high-energy radiation.

We note that in our model, water abundances change due to radial drift and oxygen is conserved, thus the chemisputtering reactions can also reduce in efficiency due to having already used up large amounts of oxygen (initial abundance of H$_2$O and refractory C is comparable, see Table \ref{tab:species}). The assumed final products of potential further reactions are chosen to be C$_2$H$_2$ for the reaction of amorphous carbon and molecular hydrogen and CO for the reaction with water.

Given a yield $Y$, the surface densities of the species get updated within the condensation/evaporation substep (see Sect. \ref{sec:numerical_scheme}) by a change of
\begin{equation}
    \dot{\Sigma}_{{\rm ref. C,}j} = \mu_{\rm ref. C} \frac{3 \left(1-f_m\right)}{4\pi \rho_s s_0 H}  \Sigma_{\rm ref. C} Y_j \sqrt{ \frac{2 k_{\rm B} T}{ \mu_j}} \frac{\Sigma_j}{\mu_j}\,,
	\label{eq:sigma_dot_chemisputt}
\end{equation}
where the subscript $j$ is either H$_2$ or H$_2$O and we use exponential relaxation to avoid overshooting and limit rates to avoid surface densities to drop below zero. The factor $(1-f_m)$ enters because we use here the surface and size of small grains only, consistent with our treatment for condensation (see Eq. \eqref{eq:decay_rate_condensation_evaporation}). Typically, the size of large grains in the inner system is of order centimeter, thus a factor \SI{1e5}{} larger than $s_{0}$. For $(1-f_m)\sim\SI{1e-2}{}$, this leads to an error on the order of \SI{1e-3}{} from neglecting large grain surface. A more significant assumption is that we assume coagulation-fragmentation equilibrium \citep{Birnstiel2011} at all stages, implying reproduction of small grains on timescales shorter than all reactions and even in the regime where significant and rapid mass loss from chemisputtering occurs. This assumption has so far been tested, and found to hold relatively well, for condensation \citep[e.g.][]{Gurrutxaga2026a}, but not for carbon destruction. Considering the steeper temperature dependency of condensation and evaporation rates compared to the chemisputtering rates used here, we consider this assumption justified for the purposes of our exploration.

\begin{table}
	\caption{Explored Disk Parameters}
	\label{tab:modelParams}
	\centering
	\begin{tabular}{r c c}
		\hline\noalign{\smallskip} 
		Parameter & Symbol &  Value (variation)\\
		\hline\hline\noalign{\smallskip}  
		Stellar Mass & $M_{\star}$ & \SI{1}{\msun}\\
		Initial Disk Mass & $M_{\rm disk}$ & \SI{0.1}{\msun} \\
		Gas S. dens. (\SI{5.2}{au}) & $\Sigma_0$ & \SI{391.6}{\gram\per\centi\meter\squared} \\
		Disk Viscosity & $\alpha $ & \SI{1e-3}{} (\SI{1e-4}{})$^{(a)}$\\
		Gas slope & $\beta_\mathrm{g}$ & 0.9\\
		Inner edge & $r_{\rm in}$ & \SI{0.055}{\au}\\
		Exponential cut-off & $r_{\rm out}$ & \SI{62.59}{\au}\\
		X-ray luminosity & $L_X$ & \SI{3.802e29}{erg/s}\\
		Ext. UV field & $\mathcal{F}_{\rm FUV}$ & \SI{10.9}{G_0} \\
		Ini. dust to gas ratio & $\delta_{\rm dg}$ & \num{0.0158} $^{(b)}$\\
		Frag. velocity & $v_\mathrm{frag}$ & \SI{2}{} (\SI{10}{})\,m$/$s$^{(c)}$\\
		Dust grain density & $\rho_{\rm s}$ & \SI{1.675}{g\per\centi\meter\cubed}\\
		Dust monomer size & $s_{0}$ & \SI{1e-5}{\centi\meter}\\
		\hline\noalign{\smallskip}
		\multicolumn{3}{l}{\textbf{Infall simulation variations}}\\
		Initial Disk Mass & $M_{\rm disk}$ & \SI{0.01}{\msun} \\
		Gas S. dens. (\SI{5.2}{au}) & $\Sigma_0$ & \SI{39.16}{\gram\per\centi\meter\squared}\\
		Initial Infall Rate & $\dot{M}_{0}$ & \SI{9e-7}{} (\SI{5e-6}{}) $\msun/$yr$^{(d)}$ \\
		Infall Timescale & $\tau_{\rm inf}$ & \SI{1e5}{\year} \\
		\hline\noalign{\smallskip}
		\multicolumn{3}{l}{\textbf{Late M dwarf simulation variations}}\\
		Stellar Mass & $M_{\star}$ & \SI{0.1}{\msun}\\
		Initial Disk Mass & $M_{\rm disk}$ & \SI{0.01}{\msun} \\
		Gas S. dens. (\SI{5.2}{au}) & $\Sigma_0$ & \SI{130}{\gram\per\centi\meter\squared} \\
		X-ray luminosity & $L_X$ & \SI{3.802e28}{erg/s}\\
		Ext. UV field & $\mathcal{F}_{\rm FUV}$ & \SI{1.09}{G_0} \\
		Exponential cut-off & $r_{\rm out}$ & \SI{19.79}{\au}\\
		Initial Infall Rate & $\dot{M}_{0}$ & \SI{0} (\SI{9e-8}{\msun/yr})$^{(e)}$ \\
		%Direct plts. form. & $\epsilon_{\rm plts}$ & \rb{might change}\num{0}\\
		%Trap efficiency & $\epsilon_{\rm t}$ & \rb{todo} $^{(b)}$\\
		%Trap spacing & $d_{\rm t}$ & $5 H$ $^{(b)}$\\
		%Trap lifetime & $\tau_{\rm t}$ & $100 \times 2\pi/\Omega_{\rm K}$ $^{(b)}$\\
		%Planetesimal ice density & $\rho_{\rm plts, ice}$ & \\
		%Planetesimal rock density & $\rho_{\rm plts, rock}$ & \\
		\hline
		\multicolumn{3}{l}{\textbf{Notes and References.}}\\
		\multicolumn{3}{p{.9\linewidth}}{ $^{(a)}$ Values in brackets are used in separate variational runs, here: low-viscosity case} \\
		\multicolumn{3}{l}{ $^{(b)}$ \citet{Magg2022} } \\
		\multicolumn{3}{l}{ $^{(c)}$ bracket: Fast drift variation} \\
		\multicolumn{3}{p{.9\linewidth}}{ $^{(d)}$ bracket: Massive Infall variation, the total infalling mass is increased} \\
		\multicolumn{3}{p{.9\linewidth}}{ $^{(e)}$ bracket: M dwarf simulation with infall with lower initial disk mass.} \\
		%\multicolumn{3}{l}{ $^{(b)}$ \citet{Lenz2019} } \B\\
		\hline
	\end{tabular}
	\vspace{1ex}
	%{\raggedright \textbf{Note.} Variations in brackets refer to the viscous disk case.\par}
\end{table}

\subsection{Initial conditions}
\label{sec:initial_conditions}
We initialize the disk with values listed in Table \ref{tab:modelParams}, that is, with a Solar metallicity and composition, a relatively large disk mass of \SI{0.1}{\msun} and a size from the observed disk distributions as discussed in \citet{Emsenhuber2023}. The simulations with infall, in the nominal case, contain an order of magnitude less disk mass initially with the remainder added as infall. The infall decay timescale is chosen to be \SI{1e5}{yr}, therefore an initial $\dot{M}$ of \SI{9e-7}{\msun/yr} was chosen. For a run with extended decay timescale, we adjusted the  $\dot{M}$ to \SI{9e-8}{\msun/yr} for the same reasons. To explore what an overall larger mass budget would imply, we also explore a case with an infall rate of \SI{5e-6}{\msun/yr}  -- the Massive infall case. Thus, we work with an increased total mass with an equal 100\,kyr decay timescale compared to the less massive, nominal infall scenario.

For the low stellar mass cases (see lowest section in Table \ref{tab:modelParams}), we reduced the disk linearly proportionally in mass and by a $\sqrt{10}$ in size. If activated, the infall rate is also linearly scaled with mass while keeping the decay timescale equal.

\begin{figure*}[htpb]
	\centering
	
	% --- Panel 1 ---
	\begin{minipage}[t]{0.35\textwidth}
		\centering
		\textbf{\textsf{Nominal}}\\
		\includegraphics[height=9.2cm, trim= 5 0 10 5, clip]{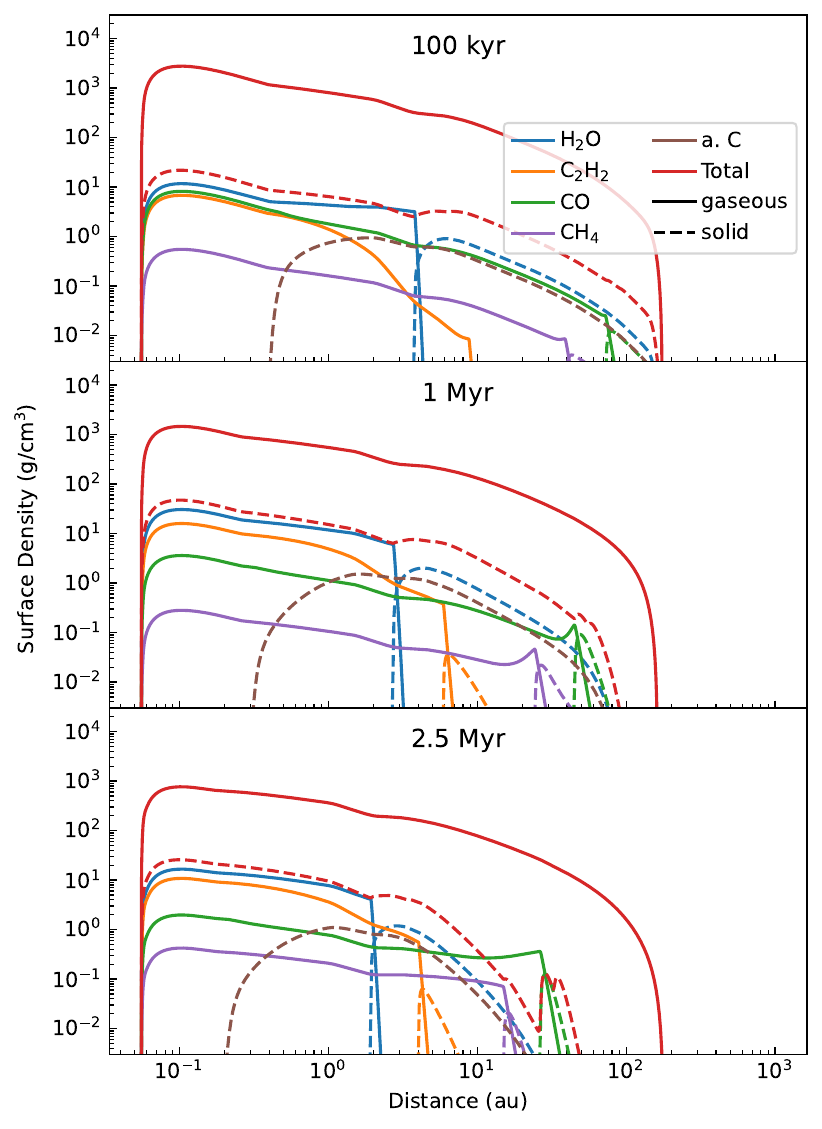}
	\end{minipage}%
	% --- Panel 2 ---
	\begin{minipage}[t]{0.31\textwidth}
		\centering
		\textbf{\textsf{No Carbon Destruction}}\\
		\includegraphics[height=9.2cm, trim=48 0 10 5, clip]{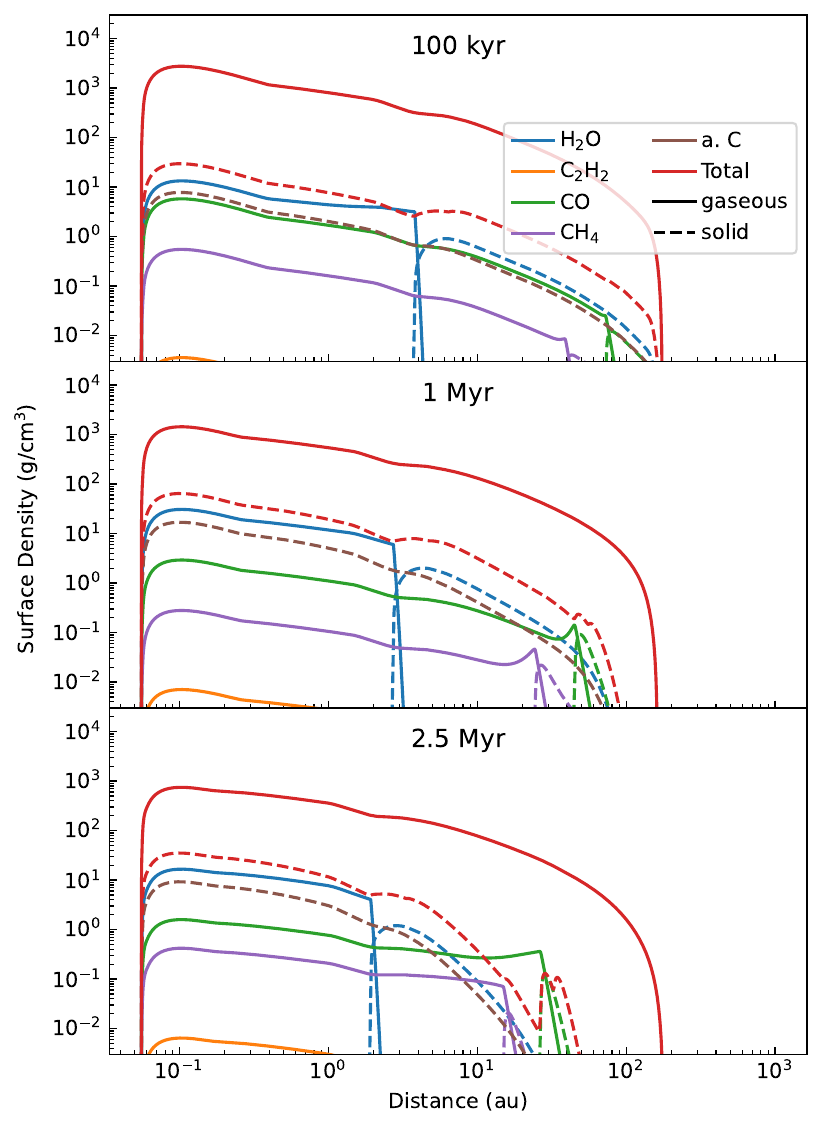}
	\end{minipage}%
	% --- Panel 3 ---
	\begin{minipage}[t]{0.32\textwidth}
		\centering
		\textbf{\textsf{Fast Drift}}\\
		\includegraphics[height=9.2cm, trim=48 0 0 5, clip]{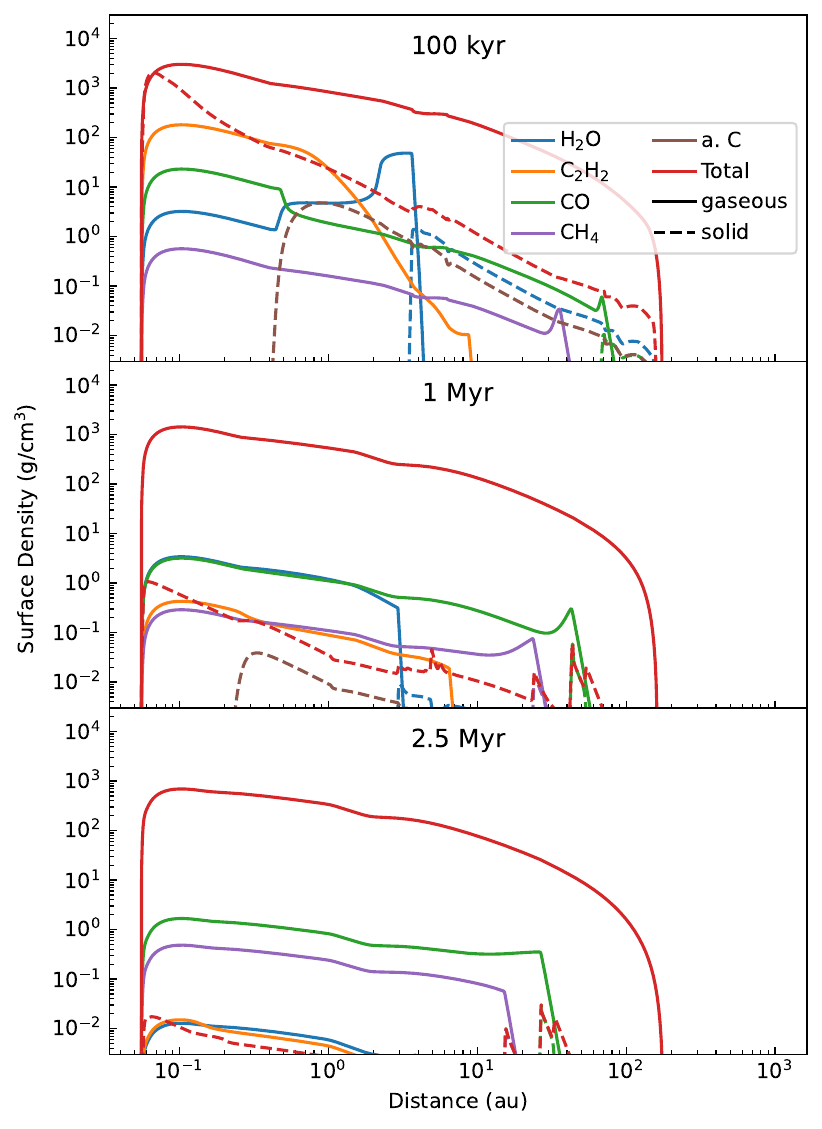}
	\end{minipage}%
	
	\caption{Evolution of surface densities under different physical assumptions: (left) nominal case without infall but with chemisputtering reactions and $\alpha=10^{-3}$, (middle) without chemisputtering reactions, and (right) increased fragmentation velocity $v_{\rm frag}=\SI{10}{m/s}$ leading to faster radial drift of solids.}
	\label{fig:surf_dens_comparison}
\end{figure*}

Chemical abundances are obtained by starting with a Solar elemental budget \citep{Magg2022} as input for Fastchem COND \citep{Kitzmann2024} to calculate condensed phases. The refractory elements, most importantly Fe, Mg, Si, are relevant for the determination of the volatiles bound in minerals. Further, 50\% of the carbon budget is added as amorphous carbon. Lastly, ice abundances follow those observed in low-mass star forming regions collected by \citet{Boogert2015}. The resulting abundances can be found in Table \ref{tab:species}. This methodology is chosen because it can be easily extended to general stellar compositions and will be detailed in a work dedicated to planetary population synthesis where such a general approach is required (Burn et al., in prep).

\section{Results}
\subsection{Global disk evolution}
As a first analysis, we compare the surface density evolution of the relevant species of a nominal case with chemisputtering reactions and the case without for our nominal disk with little solid drift and no infall. The resulting surface density profiles are shown in the left and middle panel of Fig. \ref{fig:surf_dens_comparison}, respectively.

The solid surface density evolves on timescales shorter than the gaseous disk, that means radial drift timescales are shorter than viscous timescales, although the differences are not as large as in other works \citep{Mah2023} due to a higher viscosity and thus reduced particle stokes numbers (Eq. \ref{eq:pebble_size}). Thus, the pattern that the water is depleted first, over a viscous timescale at the water iceline, cannot yet be seen from the figure. On the contrary, due to less efficient photoevaporative mass loss of ices compared to gas \citep{Burn2022}, the H$_2$O to CO ratio increases in the inner disk between 1 and 2.5\,Myr for both the cases with our without carbon destruction. This can also be seen when comparing the mass sinks of CO and H$_2$O in Figs. \ref{fig:massconservationco} and \ref{fig:massconservationh2o}, respectively: The loss of gaseous CO via photoevaporative winds dominates over other loss terms. Compared to gaseous loss, solid ices are relatively inefficiently entrained in photoevaporative (especially internally-driven) winds \citep{Burn2022}. For H$_2$O, which is condensed in the whole region where photoevaporation is active, loss is thus inefficient. These results complement the regime studied by \citet{Lienert2024} who explored more rapid radial drift of solids, typically gap-opening strong internal photoevaporation, and no entrainment of solids in winds (which we consider justified for internally driven photoevaporation).

\subsection{The effect and effectiveness of chemisputtering}
Moving to the main topic of the work, we can see that the expected removal of amorphous carbon (labeled a. C in Fig. \ref{fig:surf_dens_comparison}) from the grains takes place at locations of a few tenths of an au (dashed gray line in Fig. \ref{fig:surf_dens_comparison}). Furthermore, the C$_2$H$_2$ production leads to outward diffusion and recondensation of this species at the respective iceline located at 2-3 au similar to the scenario drawn by \citet{Houge2025a}.

The inner disk surface density of C$_2$H$_2$ can reach the same order of magnitude and exceed CO in the early stage and later, when H$_2$O starts to decrease, it can approach the amount of H$_2$O. Similar to water, C$_2$H$_2$ is not yet affected by internal photoevaporation with a radial onset around 10\,au where it is in condensed form and not entrained in winds. It is also noteworthy that the overall dust surface density in the inner disk is visibly reduced even on the logarithmic scale in Fig. \ref{fig:surf_dens_comparison}. We therefore expect an effect of the carbon removal process on planet formation in the inner disk by reducing the amount of solid mass and thus growth of planets.

\begin{figure}
	\centering
	\textbf{\textsf{Fast Drift}}
	\includegraphics[width=1\linewidth,trim=0 5 5 5, clip]{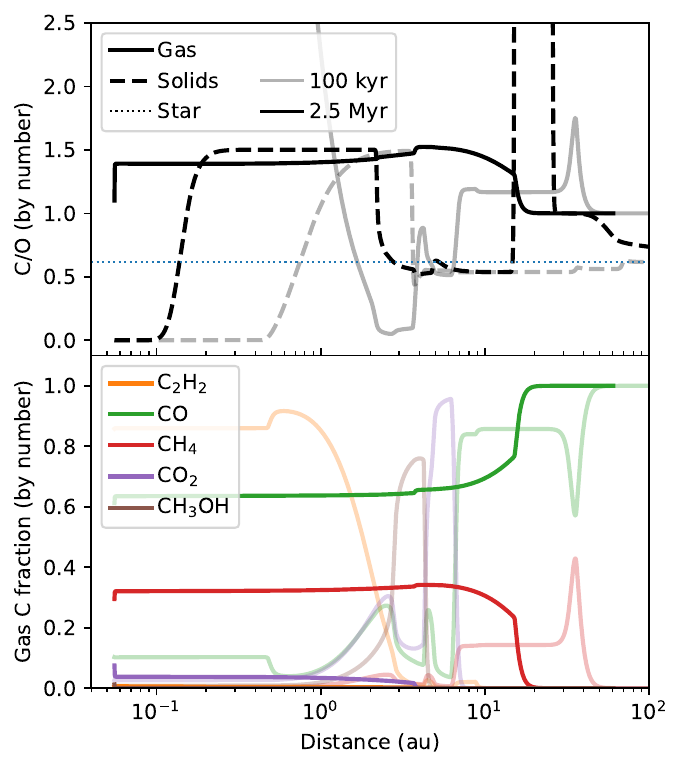}
	\caption{Radial profile of the C/O number ratio (top) for the fast radial drift scenario with corresponding gas speciation (bottom). The C/O ratio shows typical patterns at the condensation lines with an increase at the CH$_4$ line due to enhanced values from sublimation. We note that the late stage solids are associated to a low overall abundance (see Fig. \ref{fig:surf_dens_comparison}). The lower panel shows the gas phase carbon fraction of each carbon carrier. Transparent lines correspond to the early stage after 100\,kyr, opaque lines to the CO dominated phase after 2.5\,Myr.}
	\label{fig:c_o_high_vfrag}
\end{figure}

For the case of more rapid radial drift of solids, which we obtain by increasing the fragmentation threshold\footnote{While laboratory experiments favor lower fragmentation velocities than \SI{10}{\meter\per\second}, this modification is equivalent to varying the small scale turbulence $\alpha_t$ (see Eq. \ref{eq:pebble_size}) which is not well constrained.}, the surface density evolution becomes more dynamic. In the right panel of Fig. \ref{fig:surf_dens_comparison}, we see the effect of more chemisputtering reactions due to the increased supply of solids. The ice and carbon lines remain at the same locations due to no effect of the solid drift on the temperature in our model (no opacity change). After 100\,kyr, the inner disk abundances are dominated by the released C$_2$H$_2$ which leads to a high C/O$\sim$1.5 ratio in the inner disk (see Fig. \ref{fig:c_o_high_vfrag}, top). In addition, a distinct increase in CO and corresponding decrease in H$_2$O due to the reaction of amorphous carbon with H$_2$O to form gaseous CO can be seen. The snapshots at 100\,kyr and 2.5\,Myr in Fig. \ref{fig:c_o_high_vfrag}, bottom, visualize the very different states of a C$_2$H$_2$ and H$_2$O dominated early phase (transparent lines), and the late CO-rich stage with a moderate, slowly declining contribution from CH$_4$. We note that whether the disk reaches a C/O of unity and a carbon and oxygen budget being fully dominated by CO depends on the lifetime and radius of the disk as well as the outer disk temperatures influenced by the assumed background cloud temperature $T_{\rm cloud}$.

\begin{figure*}
	\centering
	
	% --- Panel 1 ---
	\begin{minipage}[t]{0.35\textwidth}
		\centering
		\textbf{\textsf{Infall}}\\
		\includegraphics[height=9.2cm, trim= 5 0 6 5, clip]{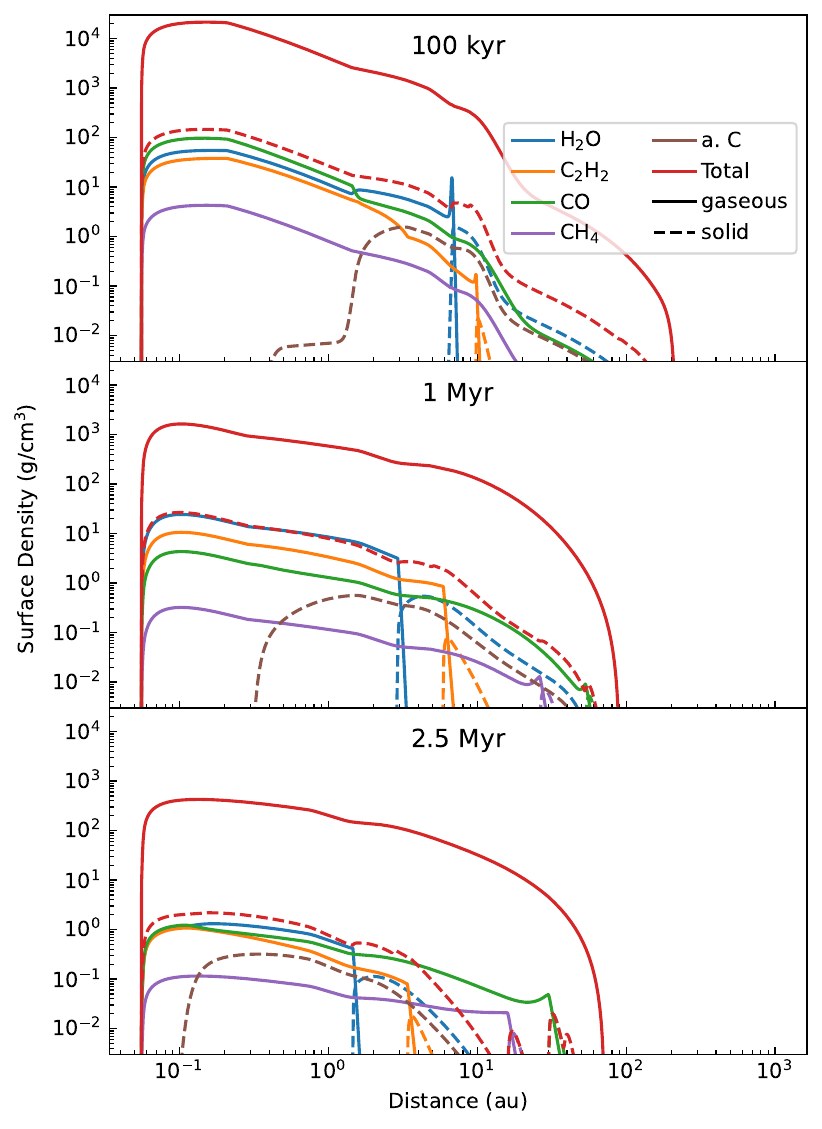}
	\end{minipage}%
	% --- Panel 2 ---
	\begin{minipage}[t]{0.31\textwidth}
		\centering
		\textbf{\textsf{Infall\&Fast Drift}}\\
		\includegraphics[height=9.2cm, trim=48 0 6 5, clip]{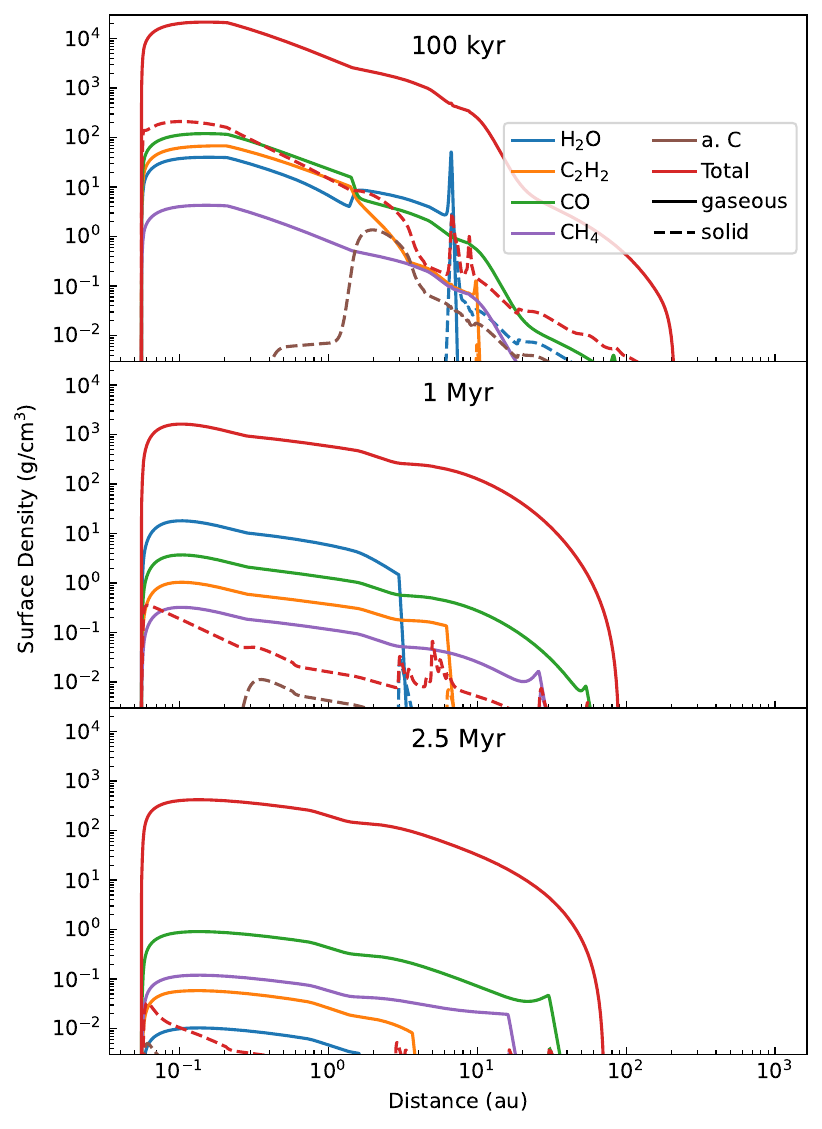}
	\end{minipage}%
	% --- Panel 3 ---
	\begin{minipage}[t]{0.32\textwidth}
		\centering
		\textbf{\textsf{Massive Infall}}\\
		\includegraphics[height=9.2cm, trim=48 0 0 5, clip]{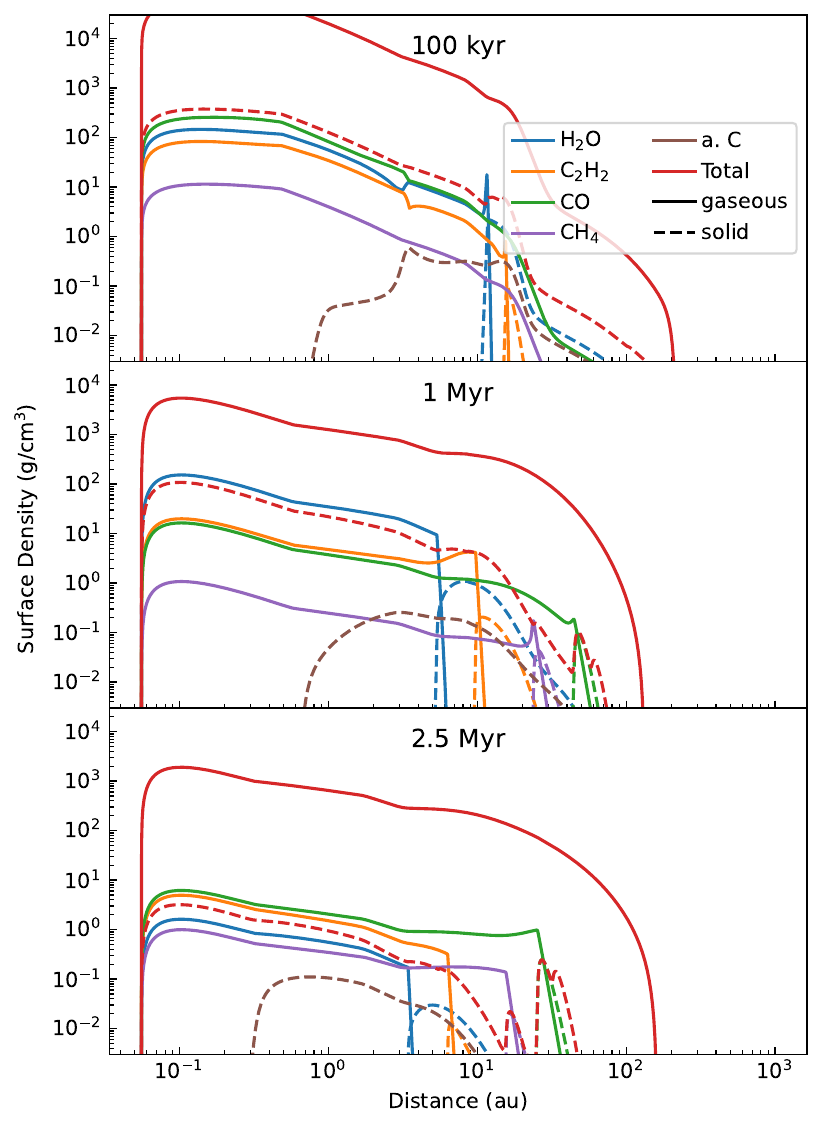}
	\end{minipage}%
	
	\caption{Evolution of surface densities with infall of material: (left) nominal infall case which has the same total mass as the nominal simulation and $\alpha=10^{-3}$, (middle) as nominal infall but with faster solid drift ($v_{\rm frag}=\SI{10}{m/s}$), and (right) increased infall rate with $\dot{M}_{0}=\SI{5e-6}{\msun/yr}$.}
	\label{fig:surf_dens_comparison_infall}
\end{figure*}

\subsection{Surface density evolution with infall into inner disk}
The previous investigations resulted in carbon depleted regions confined to close proximity of the star. For the Solar System, it is likely that a hotter, earlier stage is relevant for planet formation and resetting the composition in the disk. Since disks need to form, the inclusion of infall is a natural step, which was shown to influence fast processes such as dust evolution and planetesimal formation \citep{Birnstiel2010,Drazkowska2018}. A compelling case can therefore be made to include the unavoidable earlier stage of disk evolution. In this scenario, we start with a disk of a mass of 1/10 of the nominal disk (see Table \ref{tab:modelParams}) but add mass via infall \citep[following][]{Morbidelli2022}. The addition of mass, but also the increase of $\alpha$ due to infall (see description of infall method in \ref{sec:infall}) increase the disk temperature.

Figure \ref{fig:surf_dens_comparison_infall} shows three scenarios, two with a limited total disk mass (infall+present) equal to that of the nominal scenario, and one with a more massive infall where a substantial fraction of the stellar mass is passed to the disk. We further show in the middle panel the case with limited mass and fast drift.

The global surface density shows a strongly perturbed overall surface density profile due to the ongoing infall at 100\,kyr. However, on Myr timescales, the profile settles to a comparable state to the cases without infall.

From the topmost panel, the state at 100\,kyr, that is, after one decay timescale of the infall, we can see that carbon depletion is more efficient. In particular, the sustained presence of H$_2$O leads to a first carbon destruction line exterior to the full destruction via the reaction of amorphous carbon with H$_2$O to form CO. In particular, the massive infall can lead to temperatures high enough such that the process is efficient out to 2\,au. This implies a qualitative match to the Solar System carbon depletion discussed further below. Similar to the overall profile, the disks also transition in composition surface densities to states comparable to the nominal and fast drift scenarios for the infall and infall\&fast drift cases respectively. For the massive infall scenario (right panels), the disk has increased global and species surface densities with slightly enhanced relative ratios. However, these figures should not be over-interpreted as this disk is also longer-lived due to it's larger overall mass budget, so it's essentially in a younger state compared to the other scenarios. This motivates a comparison as a function of accretion rates instead of time in the next section.

\subsection{C/O evolution in the JWST region}
\begin{figure}
	\centering
	\textbf{\textsf{Solar-mass star}}
	\includegraphics[width=\linewidth,trim= 0 20 5 5, clip]{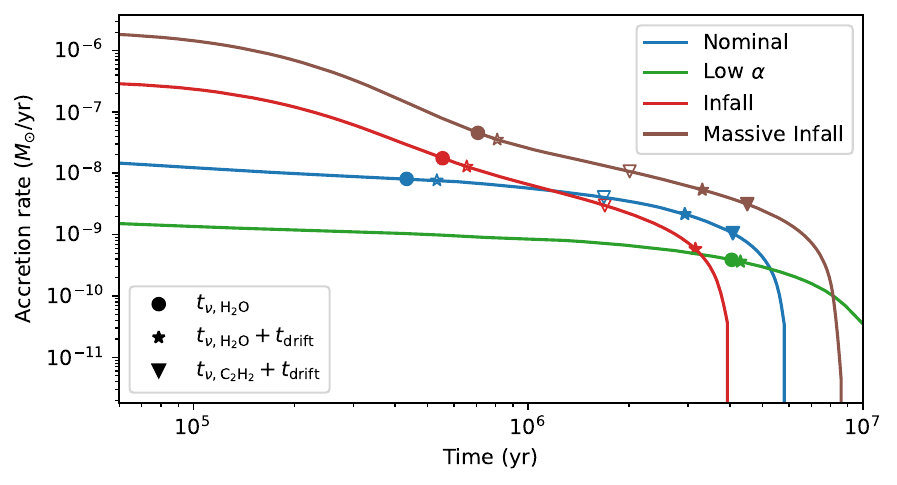}
	\textbf{\textsf{Low-mass star}}
	\includegraphics[width=\linewidth,trim= 0 5 5 5, clip]{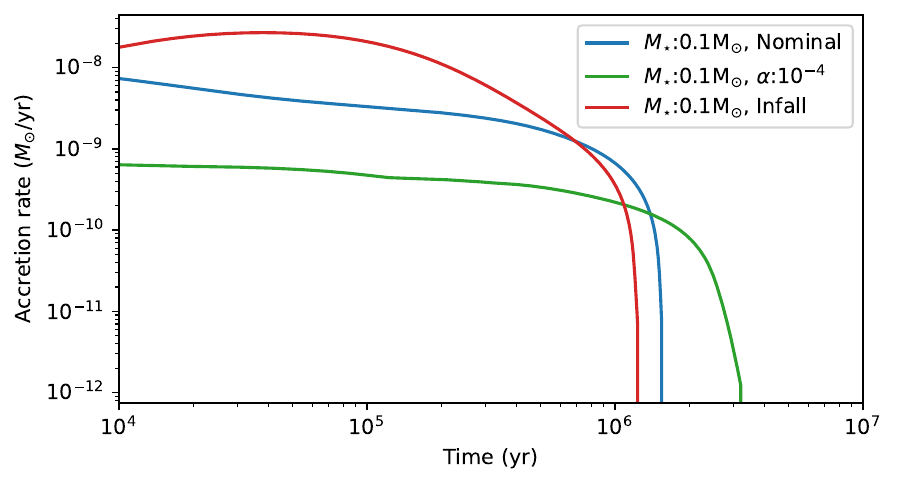}
	\caption{Accretion rate evolution of the different Solar-mass (top) and low-mass star (bottom) scenarios. Due to our set-up, the lifetime of the disk is not homogeneous. Mass accretion onto the star is in the early stage enhanced in infall scenarios and overall decreased due the lower viscosity in the low-alpha cases.}
	\label{fig:macc_aaf_t}
\end{figure}

To summarize the results of the disk evolution above, we discuss here the composition and accretion rates of the different scenarios. From Fig. \ref{fig:macc_aaf_t}, we can see that the scenarios with mass infall have higher early accretion rates. This originates from depositing mass into the inner disk where viscous timescales are short - in addition to the global increase in $\alpha$, which is significant in the case of massive infall. Scenarios with reduced $\alpha$ of \SI{1e-4}{} have correspondingly reduced accretion. Simulations with faster radial drift modified via $v_{\rm frag}$, or without carbon destruction, have an almost equal accretion rate evolution to their nominal counterparts. We note that accretion rates are not varying linear with time. Most significantly, accretion rates below \SI{1e-9}{} and  \SI{1e-10}{} for Solar-, respectively low-mass stars  decrease relatively rapidly due to photoevaporative disk clearing.

\begin{figure}
	\centering
	\textbf{\textsf{Solar-mass star}}
	\includegraphics[width=\linewidth,trim= 0 20 9 5, clip]{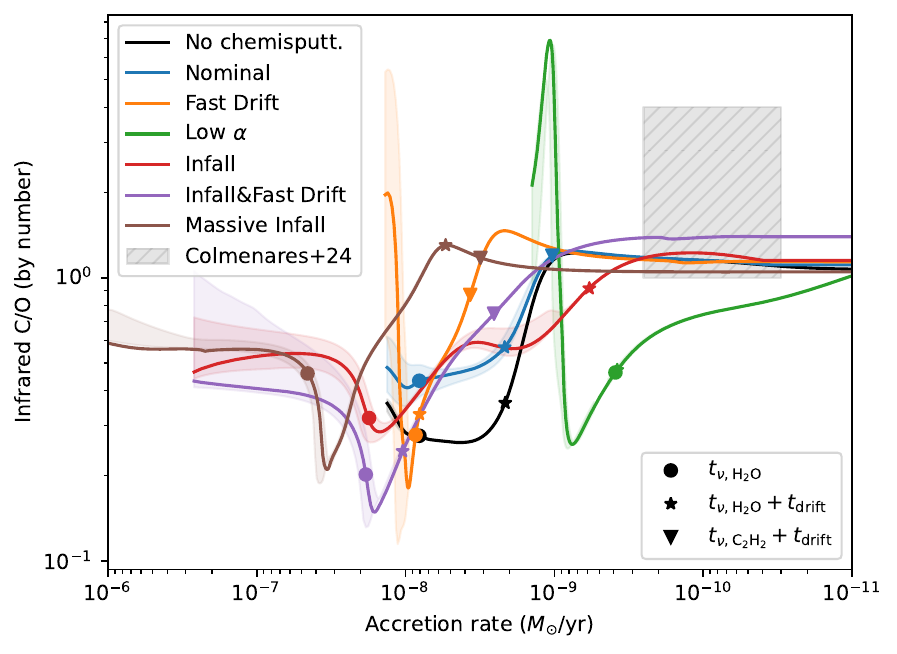}
	\textbf{\textsf{Low-mass star}}
	\includegraphics[width=\linewidth,trim= 0 5 0 5, clip]{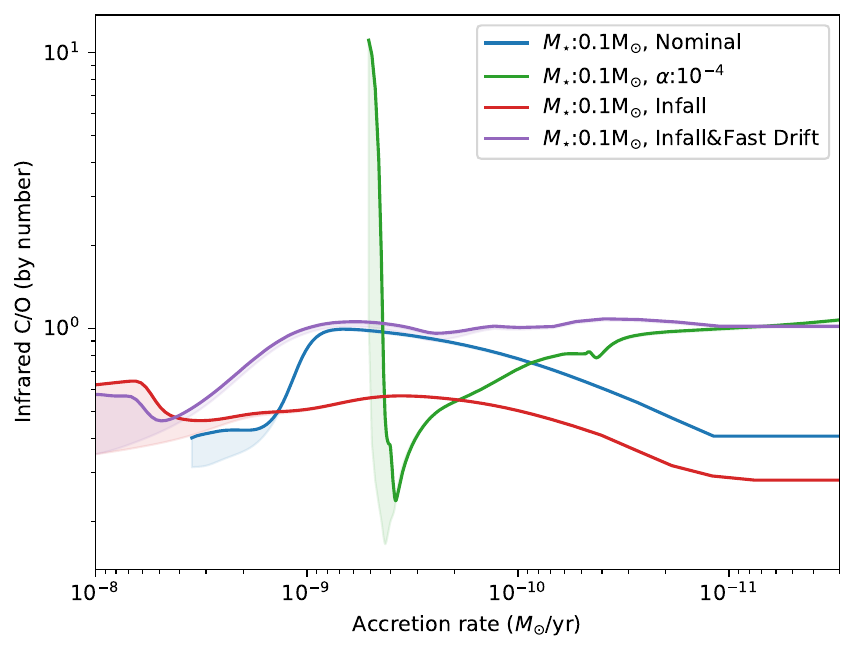}
	\caption{C/O as a function of gas accretion rate in warm regions of the disk for different Solar-type (top) or 0.1\,$\msun$ (bottom) models. The gas phase C/O value is extracted at 300 to 1000\,K (shaded region) with the solid line drawn at 600\,K. For comparison the estimate of C/O>1 and likely below 4 found by \citet{Colmenares2024} around the Solar mass star DoAr 30 is shown. The higher limit to the accretion rate for DoAr 30 is from \citet{Cieza2010} while a lower value is also chosen due to the non detection of accretion tracers by \citet{Testi2022}.}
	\label{fig:c/o_aaf_macc}
\end{figure}

Given these accretion evolutions, we can compare all scenarios as a function of accretion rate on the horizontal axis and the gas phase carbon to oxygen ratio by number in the warm inner disk (300-1000\,K) on the vertical in Fig. \ref{fig:c/o_aaf_macc}. This choice is partially motivated by the observability of accretion rates while age estimates are difficult. In addition to the simulations, we show an estimate for the transition disk DoAr 30 observed by \citet{Colmenares2024} inferring C/O > 1 for a Solar mass disk.

Drawing on the discussion of the surface densities above, we identify four main stages regulated by solid drift ($t_{\rm drift}$, estimated as 2.5\,Myr and 100\,kyr for the slow and fast drift scenarios, respectively) and gas accretion timescales at the different iceliens ($t_\nu$ from the simulation, time-averaged from 500\,kyr to 1\,Myr). There is significant overlap with previous studies \citep{Mah2023,Houge2025a} but with modifications due to the carbon release mechanism and infall.

i) In a first stage, when the mass budget in the warm disk is dominated by radial drift and water vapor has not yet diffused from the water iceline to the region probed by JWST, the abundances can reach high C/O ratios from the release of amorphous carbon. Gas phase hydrocarbon abundance and (via reaction with H$_2$O) CO can exceed water. Since water vapor diffusion will lower C/O, the extent of this phase is regulated by the viscous timescale measured at the water iceline (dotted markers in Figs. \ref{fig:macc_aaf_t} and \ref{fig:c/o_aaf_macc}, tracing well the onset of a decrease in C/O, except for low-$\alpha$, where concentration gradients drive vapor transport due to the low advection term). We find that this stage is only present for the low viscosity and fast drift cases without infall. For a realistic buildup, which we probe more realistically with the infall scenarios, the C/O is fundamentally linked to not releasing O bound in silicates but all amorphous Carbon and all ices (including water) which leads to a maximum C/O of 0.78 (see Table \ref{tab:species}). Thus, such a phase can only exist if no water-replenishing infall into the inner disk is present.

ii) After initial vapor diffusion to the inner disk, it is dominated by O-rich, water-rich vapor. For short drift timescales, it is even enhanced in water vapor compared to the carbon-bearing species since they sublimate at larger distances from the pebbles (explaining a dip in C/O). In our simulations, the corresponding accretion rates and levels of decrease vary with dips in C/O from \SI{3e-7}{\msun/yr} to \SI{2e-9}{\msun/yr} depending on infall rate (modulating global accretion rate and providing fresh Solar-composition material for the first 100\,kyr in the inner disk) and viscosity (changing the timing of water diffusion) but not on particle size. The low C/O phase duration requires fresh water influx via pebble drift. Once the pebble flux decreases (after a timescale $t_{\rm drift} + t_{\nu{\rm H}_2{\rm O}}$), C/O rises due to water depletion. For fast-drifting pebbles, the duration and also accretion rate space for low C/O is thus short, while it's more extended in time and accretion rate space for the long drift timescales in our nominal set-up.

iii) After the depletion of water, C$_2$H$_2$, as moderately volatile species will follow. In Figs. \ref{fig:macc_aaf_t} and \ref{fig:c/o_aaf_macc} the viscous timescale now calculated at the C$_2$H$_2$ snowline is marked with a triangle. C$_2$H$_2$ can contribute significantly to the inner disk C/O if it formed effectively up to the timescale on which it's depleted (see difference between Nominal (blue) and No chemisputtering (black) scenarios). In simulations with fast drift or massive infall, the production is high and concentrated enough for a peak in C/O to appear at around the corresponding timescale. For cases without large C$_2$H$_2$ production, other similarly volatile molecules like CH$_3$OH and CH$_4$ will contribute in addition to the overall highly abundant CO.

iv) After accretion of CH$_3$OH and C$_2$H$_2$, the disk is dominated by the most volatile species, that is, CH$_4$, CO, N$_2$, and H$_2$/He with a gradual evolution in that order. For the carbon-bearing species, CO is depleted last thus C/O approaches 1 (in agreement with \citealp{Lienert2024}). This regime might be most commonly observable in disks with accretion rates below \SI{1e-9}{} but it depends on viscosity with lower viscosities delaying the phase in accretion rate space.

For the scenario with infall, we note that their disk lifetimes relative to the accretion timescales can differ. The scenario with infall has the shortest disk lifetime of the Solar-mass scenarios and truncates the evolution at a timescale comparable to H$_2$O accretion (Fig. \ref{fig:macc_aaf_t}), explaining it's relatively low C/O at accretion rates below \SI{1e-9}{M_{\odot}/yr}. For the scenario with infall and rapid drift, H$_2$O is already depleted at the time of disk dispersal but C$_2$H$_2$ is less advanced, thus the C/O ratio is elevated at low accretion rates. Thus, involuntarily, this scenario has a fine-tuned disk depletion timescale relative to hydrocarbon and water accretion which can aid to lead to elevated C/O as might be present in DoAr 30 \citep{Colmenares2024}. We note however, that the depletion is a rapid process, thus this mechanism is not sufficient to convincingly explain observations of C/O significantly above unity.

The same sequence as discussed above for Solar-mass stars is found around low-mass stars (Fig. \ref{fig:c/o_aaf_macc}, bottom), with disks not generally reaching C/O far exceeding unity, that some disks observations indicate \citep{Tabone2023,Colmenares2024,Arabhavi2024} at low accretion rates (evolved disks). This is due to the ubiquitous presence of CO in that stage as well as the lower temperatures reached in the disk suppressing chemisputtering reactions.

Alternatively to the processes included here, a mechanism for the potential chemical breakup of CO to enhance C/O ratios was presented by \citet{Sellek2025}, which could help to alleviate the mismatch. A detailed comparison would require modeling (photo)chemistry as well as the vertical structure and height at which JWST probes the disk \citep{Arabhavi2024}. Indeed, such investigations have recently been done for Solar-mass disks by \citet{Arabhavi2026} and \citet{Esteve2026} who find C/O ratios below unity in agreement with our results. For low-mass stars, there seems to be mounting evidence for truly C/O>1 although detailed chemical modeling might provide a match with only moderately elevated C content, which would be closer to our results \citep{Diaz-Berrios2026}.

\subsection{Amorphous carbon line evolution and formation of enstatite chondrites and the Earth}
\label{sec:carbon_line}
\begin{figure}
	\centering
	\includegraphics[width=\linewidth]{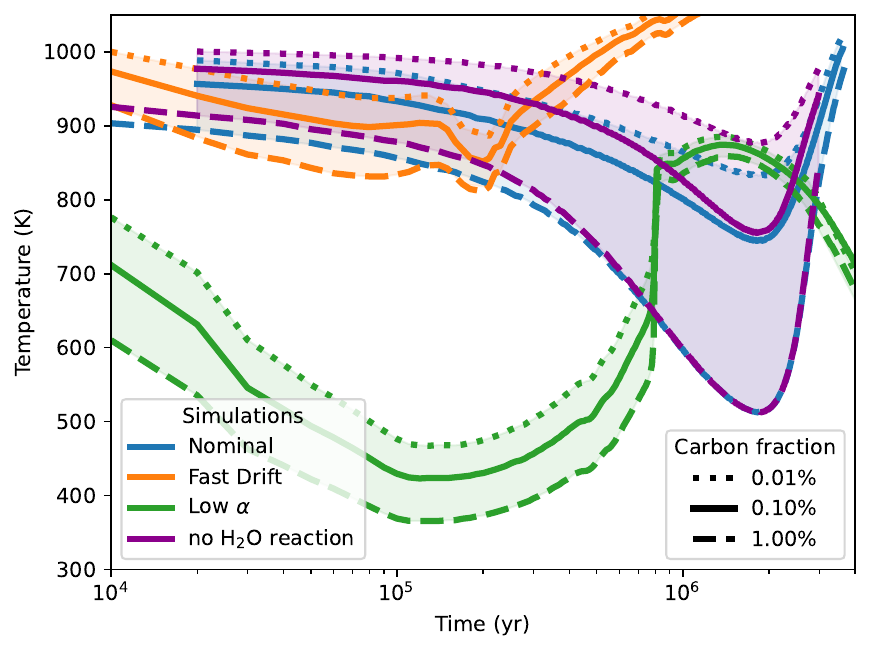}
	\caption{Temperature at carbon lines for the investigated chemisputtering mechanism. The carbon line is here measured as the point where the bulk carbon mass fraction $f_{\rm C}$ (Eq. \eqref{eq:fC}) of the modeled dust and pebbles falls below the level indicated in the bottom right legend. In contrast to icelines, the chemisputtering process leads to a more gradual depletion as a function of temperatures. Radial drift timescales are comparable for a large temperature range leading to an increased required temperature for depletion in the case of efficient radial drift. At intermediate temperatures ($\sim$800\,K), the chemisputtering with H$_2$O can dominate the removal while the first depletion is achieved via H$_2$ sputtering at lower temperatures.}
	\label{fig:c_depletion_T}
\end{figure}

The second aim of our work is to compare the location where carbon is depleted from solid grains (sometimes also called the soot line, \citealp{Kress2010}, here, we use carbon line) targeting the carbon content in Solar system bodies and the Earth. In Fig. \ref{fig:c_depletion_T}, we turn to the temperatures at which certain abundances of carbon are reached. As in \citet{Binkert2023}, carbon abundance is measured as mass fraction relative to refractories, that is, 
\begin{equation}
	f_{\rm C} = \frac{\Sigma_{\rm ref. C}}{\Sigma_{\rm ref. C} +  \Sigma_{\rm sil}}\,,
	\label{eq:fC}
\end{equation}
where $\Sigma_{\rm sil}$ sums refractory elements Mg, Fe, Si, and O surface mass densities bound in silicates.\footnote{In contrast to \citet{Binkert2023}, we did not assume pure olivine composition but used the bound masses of all Mg, Fe, Si, and O. This results in 6.5 bound atoms instead of 6 bound atoms per Si atom. Thus, the fractions should be interpreted with a 10\% level inherent uncertainty due to silicate composition.}

For the sublimation of volatile species, temperature is the deciding factor and can be used as a proxy for their icelines. However, we find, that for the here studied carbon depletion processes, a single temperature threshold is insufficient to describe amorphous carbon removal from grains. The temperature range at which the carbon fraction $f_{\rm C}$ falls to below 1\% ranges from 400 to 1000\,K. Faster radial drift of solids will lead to pollution of the inner disk with carbon leading to a higher required temperature to match the drift timescale. Also, the higher densities of reactants can compensate for temperature, that is the case in the low-$\alpha$ disk which is significantly colder than the viscously heated counterparts: Despite a lower temperature at which carbon depletion becomes significant, the location lies closer to the star at correspondingly higher densities (both $\Sigma$ terms increased and $H$ decreased in Eq. \eqref{eq:sigma_dot_chemisputt}).

We can also identify that the oxidizing chemisputtering reaction with water can significantly aid in shifting the carbon line. This is however only the case at intermediate temperatures above 750\,K. Below, the reaction with H$_2$ dominates. This low temperature regime should be interpreted carefully as laboratory data becomes unavailable and the transition at around 850\,K (see $Y_{{\rm H}_2}$ in Fig. \ref{fig:comparison_yields_molecules_varying_abundances}) was discussed as a tentative indication for a change in activation energy by \citet{Krakowski1970} (further discussion can be found in Sect. \ref{sec:limitations}).

\begin{figure}
	\centering
	\includegraphics[width=\linewidth,trim=0 7 5 7, clip]{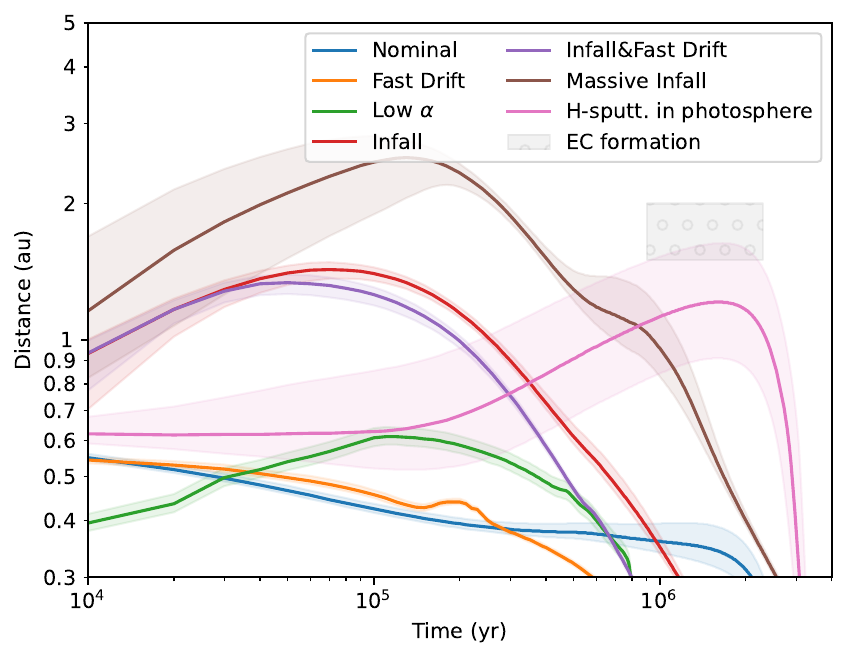}
	\caption{Comparison of locations of carbon depletion as a function of time of different scenarios around Solar mass disks. The depletion levels of $f_{\rm C}$ reaching 0.001 and 0.004 motivated by Enstatite chondrites are used as lower and upper limit of the shaded regions with a line drawn at the locations where $f_{\rm C}=0.002$ is found. For reference, the estimated age and distance of the formation of Enstatite chondrite parent bodies is indicated as grey shaded box with circular hatches \citep{Morbidelli2012,Zhu2020}. The simulation which additionally adds atomic hydrogen sputtering reactions in the photosphere (pink), assumes, optimistically, no self-shielding of hydrogen and is discussed in Sect. \ref{sec:photosphere_discussion}.}
	\label{fig:c_depletion_Solar}
\end{figure}

For comparison to constraints from the Solar system, we now move to the location of the carbon line in physical space, shown in Fig. \ref{fig:c_depletion_Solar} for the various scenarios, which we aim to compare against Solar system evidence. As most constraining observational constraint, we identified the enstatite chondrite carbon fractions, with $f_{\rm C}$ ranging from 0.001 to 0.004 \citep{Alexander2019,Binkert2023}, which formed in the inner Solar system around 1.5 to 2\,au \citep{Morbidelli2012} after a 0.9 to 2.3 Myr, as estimated by \citet{Zhu2020}. Chondrites are more pristine probes of the history of the Solar system because they never formed a metallic core (i.e. no differentiation) as evidenced by their defining chondrule content.

Earth's silicate mantle carbon content is further depleted than enstatite chondrites, comparable to the isotopically equal, but differentiated enstatite achondrites (aubrites). This level of depletion might be further aided by carbon loss during differentiation \citep{Hirschmann2021}. Moreover, there is an uncertain amount of carbon in the Earth metallic core \citep{Li2021a}, weakening the constraints on disk models provided by Earth itself.

The constraints on disk composition provided by chondrites assume that the bulk of the meteorite is representative of the composition in the Solar nebula. \citet{Okamoto2024} argue that chondrule formation can be accompanied by carbon removal \citep{Gail2017}. Therefore they used the mass fraction of carbon of the bulk but normalized them by the matrix volume $f_{\rm V, matrix}$ in chondrites instead of using direct bulk values. This leads to similar re-normalized $f'_C = f_C/f_{\rm V,matrix}$ of order one to ten percent in enstatite, ordinary, and carbonaceous chondrites and thus a less stringent constraint on grain carbon depletion. In absence of a physical complete chondrule formation process, we use here bulk carbon $f_C$, thus allowing also for chondrule formation without carbon removal.

Comets have essentially no observed carbon depletion, that is, their carbon fractions are roughly comparable to the interstellar medium at $f_C\simeq0.4$  \citep[e.g.][for 67P/Churyumov-Gerasimenko]{Bardyn2017}. The challenge for our scenarios is therefore not to explain their depletion level, but retain a part of the material which was not processed and keeps primordial, high carbon abundance in the comet region exterior to $\sim$3\,au. The refractory organics show D/H which is enhanced over meteoritic organic matter, which was interpreted as evidence for pristine carbon \citep{Paquette2021}. Nevertheless, a considerable fraction of crystalline silicates were measured by Stardust for Comet 81P/Wild 2 \citep{Brownlee2014} indicating some transport of inner disk grains to the outer disk and not complete isolation.

We find only the massive infall scenario to lead to a relatively positive result which qualitatively could explain the carbon depletion of enstatite chondrites. The peak in C-destruction distance is shifted to 200-300\,Myr compared to the estimated formation times after CAI formation of the meteorite parent bodies.

If we consider percent-level carbon fractions instead of permille, corresponding to the matrix estimate from \citet{Alexander2017} and used for comparison by \citet{Okamoto2024}, the line should extend to the outer Solar system where carbonaceous chondrites with that carbon fraction formed. As for the enstatite chondrite bulk carbon fraction constraint, this is only matched in the Massive Infall scenario at similar times.

We note that our model does not include CAI formation, so it is not clear whether there could be an earlier stage during which CAI formed. Furthermore, photospheric effects might aid to significantly deplete the disk at later times when it's no longer highly viscously heated as discussed in Sect. \ref{sec:photosphere_discussion}.

Earth's building blocks might originate from locations closer to the Sun than enstatite chondrites and the timing is less precisely known. If they formed after 100\,kyr, they can also be depleted sufficiently from carbon in all scenarios including inner disk infall. Thus, the modeling indicates that the carbon content in a scenario with low-angular momentum infall \citep{Drazkowska2018,Morbidelli2022}, carbon can be removed by chemisputtering at 1\,au to a sufficient level to explain the Earth carbon content if the timing of planetesimal formation matches.

The cometary carbon reservoir (outside 3\,au) remains above a level of $f_C=0.2$ in all our scenarios, except the Infall and the Massive Infall ones. They temporarily deplete the carbon regime from 100\,kyr to 1 Myr out to 10\,au and from 20\,kyr to 3\,Myr out to 20\,au respectively. Especially the Massive Infall scenario might be close to too much depletion of carbon in the outer disk, although not reaching the Kuiper belt and thus 67P/Churyumov-Gerasimenko \citep{Marschall2025}. However, combined with the other constraints, we still consider it our most promising scenario.

We note that in all scenarios, the carbon depletion line moves close to the star in the later stage of the disk when the temperatures are insufficient to remove the carbon from grains. Thus, if pebbles continue to drift inward until several Myr, the inner disk, and potentially Earth if it accretes pebbles, would be polluted by solid carbon again. Whether planets, and specifically Earth, accrete the carbon on pebbles is further discussed in \citet{Johansen2021} and \citet{Morbidelli2025}. In the Solar System, Jupiter likely stops this pebble flux \citep{Kruijer2017} after 1\,Myr and the formation of required planetesimals and planets would, even without a full trapping of dust in Jupiter's gap \citep{Stammler2023}, reduce the amount of pebbles which actually arrive in the inner disk. Figure \ref{fig:c_depletion_Solar} also does not do justice to the fact that the pebble flux decreases over time, so the meteorite parent bodies forming might be dominated in mass by the earlier stages.

From the composition of enstatite chondrites, it can be inferred that they formed in an environment with significant carbon to oxygen enhancement in the gas phase (0.8-1), classically inferred from the presence of otherwise impossible mineral phases like oldhamite (CaS) under the assumption of equilibrium chemistry during condensation of the minerals \citep{Larimer1979,Lodders1993,Lin2022}. In our scenario with massive infall, the gas C/O ratio in the inner disk increases after 1 Myr to 3 Myr significantly to values around 1.5, transitioning over the required C/O ratios to values which might actually be too carbon-rich for the enstatite chondrule production. Nevertheless, there exist a timeframe where the enstatite building block could locally form and their composition might be naturally matched in the evolving inner disk scenario with early oxygen depletion. This motivates future investigations into dust reprocessing and formation of minerals in a dynamic disk evolution framework with additional heating mechanisms.

\section{Discussion}

\subsection{Estimates of the effect of photospheric chemisputtering reactions}
\label{sec:photosphere_discussion}
A promising location for organic carbon destruction is the photosphere of the disk, which is the basic idea in the works by \citet{Klarmann2018,Binkert2023,Okamoto2024}, and \citet{Vaikundaraman2025}. These studies discussed oxidation reactions or direct destruction of grains due to high-energy photons (photolysis), while there were no studies including the chemisputtering reactions with hydrogen discussed by \citet{Lenzuni1995} in this context. While we concluded that there is not enough atomic hydrogen for chemisputtering with H to be a major effect at the midplane (see Fig. \ref{fig:comparison_yields_molecules_varying_abundances} and Sect. \ref{sec:chemisputtering}), this might be different at high altitude.

\citet{Klarmann2018} presented a model which allows an efficient way to estimate the vertical location where an optical depth of one for incoming radiation is reached and therefore the fraction of the disk material exposed to high-energy photons as a function of the midplane surface density. We follow this approach and predetermined the exposed surface density before the run assuming an opacity of \SI{2e4}{\centi\meter\squared\per\gram} and a power-law size distribution of grains. Further, we follow their photospheric temperature estimate $\SI{750}{\kelvin}\times \left(r/\SI{1}{au}\right)^{-0.6}$ and assume that above this layer, the hydrogen molecules have photo-dissociated and formed a pure H atom layer. This led to efficient chemisputtering production via reaction with H atoms, which was expected given that the yield per atom is at the percent level -- much higher than that of H$_2$. As was found by \citet{Klarmann2018}, what limits the process is actually the mixing time $t_{\rm mix} = H^2/\nu$, where we assume vertical mixing to be equal to the viscosity used for radial angular momentum transport. With these assumptions, we find a significant increase in the carbon depletion distance (see Fig. \ref{fig:c_depletion_Solar}), which would make this process a promising candidate to explain the carbon in the Solar nebula depletion recorded by meteorites.

However, this calculation neglects self-shielding of radiation from H$_2$ atoms, which would inhibit the emergence of a pure atomic layer down to the tau=1 surface of the dust. Indeed, that the hydrogen dissociation front lies at extended heights can be seen for example in the results presented by \citet{Woitke2024a}. This effect would strongly suppress the production due to the exponential decrease of the dust density, potentially limiting the overall efficiency of the process, and even if not, require an order of magnitude longer mixing time ($~\sim4\,H$ vertical distance to cover instead of the assumed $1\,H$). Furthermore, dust and gas temperatures can differ in the exposed layers. These crude estimates should motivate further studies with vertically resolved, photochemical models and processes should be combined, including oxidation and direct photolysis of the carbon (if it occurs in hydrogenated form) in addition to the here considered chemisputtering reactions with H radicals.

\subsection{Implications for planetary elemental diversity}
Independent on the exact makeup and destruction process, the refractory carbon phase necessarily needs to volatilize to reproduce the Solar system constraints. Also, it naturally provides a mechanism to increase the C/O ratio in the disks. Therefore, the conclusion that carbon-depleted planets can form in the inner disk is close at hand. However, our modeling efforts reveal that relatively extreme environments are necessary to remove carbon at larger orbital distances. This relies on the assumption of more refractory phases of carbon in line with the ISM constraints and accounting for the experimental evidence that residue of carbon can remain to high temperatures. If these assumptions remain valid, we envision that not all disks reached the conditions to remove carbon from grains during early stages of the protoplanetary disk out to the water snowline. This would then imply that a population of planetesimals could have formed which include refractory carbon but not water. If the planetesimals subsequently start to accrete carbon-rich pebbles they might become carbon-rich planets. The same result could also be obtained via planetesimal accretion if $^{26}$Al is not abundant and the planetesimals might thus not differentiate and lose carbon readily \citep{Lichtenberg2019,Hirschmann2021}.

A carbon-rich population of planets due to formation exterior to the carbon depletion line was previously suggested in the literature \citep[e.g.][]{Kuchner2005,Kress2010,Li2021,Bergin2023}. Recently, this line of research was intensified with works covering interiors, formation, and atmospheres \citep{Mousis2024a,Lin2025,Li2026}. According to the scenario presented here, there could exist both relatively oxygen-poor planets rich in carbon likely forming in a more terrestrial scenario (with bulk C/O$\sim$1.5, dominated by solids) and planets accreting the bulk of their mass outside of the water snowline thus accreting a mixed carbon and water rich composition (bulk C/O around 0.5). The latter category might correspond to the sub-Neptunes \citep{Burn2024}. Further research is required to determine the fate of the accreted carbon -- similar to investigations of water partitioning \citep{Burn2026a}. Carbon could form volatile molecules and enrich the atmosphere, settle to an additional layer \citep[motivated and adopted by][]{Lin2024}, be sequestered into the mantle, or continue further into a reservoir in the iron core \citep{Werlen2025}.

\subsection{Limitations and further developments}
\label{sec:limitations}
There are a number of simplifications in the model for ease of implementation whose effect should be studied further. On the dust modeling side, the twopop model \citep{Birnstiel2012} is not an equivalent substitute to a dust coagulation model with resolved sizes. For the available surface for chemisputtering and condensation, we assumed a two discrete-sized distribution of solids in agreement with the twopop assumption and neglected large particles. Since the rates are proportional to $1/s$ and maximum and minimum particle sizes are $\sim\SI{0.1}{cm}$ and \SI{1e-5}{cm}, this gives a factor 300 larger rates for the small particles even if the size distribution is fragmentation dominated and mass is concentrated with $f_m=0.97$ in large pebbles. Thus, the assumption is well justified up to percent-level precision if sizes are truly discrete. While in reality, there is a power-law size distribution with not the full e.g. 3\% of mass concentrated in monomer-sized grains, there are more significant uncertainties on the available surface such as the surface coverage of the materials, as well as porous and non-spherical grains.

Twopop was found to trap solids too efficiently in pressure bumps \citep{Eriksson2026}. Since we model here smooth disks, this partially justifies the use of twopop but the surface density structure around the icelines can still be affected, which should be further investigated, for example with the similarly efficient TriPoD \citep{Pfeil2024,Kaufmann2025a}.

We did not change the density of dust with compositions. Since this is not an order of magnitude change, we do not expect large differences. Further, the Stokes number and thus the aerodynamic behavior remains equal under a bulk grain density change (see Eq. \ref{eq:pebble_size}).

A more significant effect have the assumptions on the fragmentation velocity as it directly impacts the dynamic behavior of the pebbles. We investigated values of \SI{2}{\meter\per\second} and \SI{10}{\meter\per\second} irrespective of composition. A change in fragmentation behavior at the water snowline was commonly discussed in the literature but more recent experiments indicate a more transient temperature-dependent enhancement of the sticking properties (175\,K to 200\,K at ambient pressure) around the iceline instead of a globally enhanced sticking efficiency for water ice \citep{Musiolik2019}. Since fluxes are radially conserved, the locally increased particle size, and thus drift velocity, will lead to a corresponding decrease in pebble surface density just exterior to the water iceline. This will not affect the global behavior of the disk composition evolution. Locally, Stokes number dependent processes, such as planetesimal formation and pebble accretion, will however be affected.

The dust opacities consistently are not coupled to the composition model, instead we use opacities by \citet{Bell1994}. For a discussion of the effect, we refer to \citet{Savvidou2020,Woitke2024}.

Here, the diffusivity of the dust is not varied with dust-to-gas ratio or Stokes number. Investigations into the process were, for example, conducted by \citet{Hyodo2019} and \citet{Ida2021} and show an effect on the local dust enhancement which would affect planetesimal formation.

We caution that the scenario with massive infall is not fully developed. An infall as significant as that would lead to a change in stellar mass which is not included here. While outflows might remove some mass, the added total mass amounts to a significant 0.5\,$\msun$. This is also the reason why we did not explore more massive infall scenarios, it should be seen as an upper limit to which we can push the models.

The laboratory data on chemisputtering reactions of amorphous carbon with hydrogen is sparse and at low radial drift timescales, the carbon depletion location found here is dominated by this process (Sect. \ref{sec:carbon_line}). We followed \citet{Borderies2025} and relied on experimental data collected by \citet{Krakowski1970}. The low-temperature regime was explored at that time at atmospheric pressure or significantly above. Later works have often employed more pure and isotropic graphite and no longer found measurable reactions with hydrogen molecules \citep[e.g.][]{Balooch1975,Baumgarten2000} while the pathway via reactions with hydrogen radicals remained an option. The measured yield at higher temperature might have been affected by thermal dissociation of hydrogen and subsequent reactions of H radicals instead of direct reactions with H$_2$. This would imply that our direct inclusion of reactions with H$_2$ is skipping a step and a more physical approach would be to include thermal dissociation and only account for reactions with H radicals. However, on astrophysical, amorphous carbon, the surfaces of the grains might adsorb hydrogen and potentially dissociate them on the surface (similar to the OH production discussed in Sect. \ref{sec:chemisputtering}) as investigated via ab initio simulations by \citet{Chen2024a}. This would again support the use of an effective H$_2$ yield although a framework would need to be developed for these grain surface reactions for more precise estimates. It is possible that the sub-850\,K tail of the H$_2$ yield (see Fig. \ref{fig:comparison_yields_molecules_varying_abundances}) covers this mechanism where a lower activation energy was reported for this regime \citep[see references within][]{Krakowski1970}.

Independent of these considerations, our H$_2$ rates depend on data obtained at different pressures and are for the lowest temperatures extrapolations of the available data. Thus, they could overestimate the carbon destruction efficiency. On the other hand, there are carbon destruction mechanisms not included here such as ion-induced erosion and photolysis and carbon could have a more volatile composition (see Sect. \ref{sec:intro}), which would lead to more efficient carbon destruction and lower again the required temperatures found.

Lastly, we modeled disk evolution in smooth disks. The presence of sub-structures can alter the inner disk evolution by truncating the influx of pebbles \citep{Kalyaan2021,Kalyaan2023,Mah2024,Easterwood2024,Krijt2025}. We aim in this series to couple the model to planet formation, which will provide a consistent sub-structure mechanism and thus realistic timing and locations of the pebble traps.

\section{Conclusions}
\label{sec:conclusions}
We introduce with this work a module for tracking the disk solid and gas composition within the framework of the Bern model of global planet formation and evolution \citep{Alibert2005,Alibert2013,Mordasini2009,Mordasini2012c,Emsenhuber2020a}. The aims were twofold, first a full introduction of the model and description of some numerical technicalities is required for future reference. We found an important effect of the usage of a limitation to the diffusive flux motivated by turbulence physics. It changes the shape of the surface density of gas and dust around condensation lines and suppresses the outward diffusion of gas to a more realistic degree. We further tested mass conservation of each species with positive results.

The second aim of the work is the investigation of reactions of gas phase hydrogen and water molecules with amorphous carbon on ISM-inherited grains and their effect on disk composition in a dynamically evolving disk. The approach to these chemisputtering reactions is empirically motivated and follows \citet{Borderies2025} and \citet{Lenzuni1995}. It differs from the so-far investigated midplane OH framework \citep{Gail2017} as well as from oxidation reactions or photolysis in the upper disk \citep{Klarmann2018,Binkert2023,Okamoto2024}. Nevertheless, we identified here that reactions with H radicals in the photosphere might additionally contribute to carbon depletion, although we used midplane reactions only for our main exploration.

We found that midplane chemisputtering reactions can release carbon at scales of 1\,au, and thus explain the carbon deficit of the most constraining enstatite chondrites and potentially the Earth, in scenarios with massive inner disk infall leading to significant viscous heating in the early disk. This is consistent with the scenario for Earth's formation in a disk with infall close to the star and planetesimals seeded at the silicate sublimation line \citep{Morbidelli2022}. Given the limitations of our disk temperature model, we do not claim a quantitative reproduction of the Solar System. It is possible that other mechanisms could similarly explain the removal of amorphous carbon at these temperatures. A combined model including further processes should be investigated in the future. In a disk without infall, the region at which carbon is removed is limited to the innermost few tenths of an au.

An interesting mechanism, also found by \citet{Houge2025a} but assuming more volatile carbon compounds, which we consider too optimistic, is that the irreversible nature of the carbon release leads to outward diffusion of the products, such as C$_2$H$_2$ and CO. The hydrocarbons and carbon monoxide then accrete on the star at a longer timescale than water if radial drift timescales are short. Thus, the late, inner gas disk can be enhanced in these molecules. As a potential caveat to this idea, since CO condenses at lower temperatures than hydrocarbons, we find that after a modest increase in C/O above one, the latest stage in any case approaches a CO-dominated disk with C/O of unity unless the disk evolution is truncated by photoevaporation. Our modeling of the chemisputtering reactions reveals that C$_2$H$_2$ production is efficient even if the reaction of C(s)+H$_2$O to CO competes for the carbon.

The enhanced C/O phases for Solar-type disks are in general agreement with JWST observations. For lower stellar masses, there is an ongoing debate for whether bulk disk C/O might be significantly above one, where values of C/O>1.5 would not be reproducible in this model. In general, due to the colder nature of low-mass disks, the carbon enrichment due to the carbon destruction process is more limited and disks follow more closely the outer ice disk composition (late C/O ratios dominated by CO \& CH$_4$ abundances).

We would like to point out that there are significant uncertainties and a lack of measured chemisputtering rates at low temperatures which could influence our results and motivate further development of a complete gas-refractory carbon reaction framework. In the future, owing to the implementation of the model in a full planet formation suite, we can use the results here to predict the planet and disk composition considering the effects of planetesimal and planet formation. This will be essential for understanding the formation of exoplanets for which atmospheres have been characterized via spectroscopy.

\begin{acknowledgements}
	We would like to thank J. Davoult, C. Mordasini, N. Kaufmann, A. Emsenhuber, J. Weder, D. Kitzmann, J. D. Melon Fuksman, and D. Muley for stimulating discussions and technical pointers.
	The plots shown in this work were generated using \textit{matplotlib} \citep{Hunter2007}. We acknowledge the use of ChatGPT (GTP-5.5, GTP-5.3-mini) for text revision. R.B. acknowledges the financial support of the Observatoire de la Côte d’Azur via the Poincaré fellowship, from DFG under Germany’s Excellence Strategy EXC 2181/1-390900948, Exploratory project EP 8.4 (the Heidelberg STRUCTURES Excellence Cluster), and from ERC Advanced Grant 855130.
\end{acknowledgements}

\bibliographystyle{aa}
\bibliography{library_betterbib_zotero.bib}

\appendix
\section{Species and saturation pressures}
\label{app:saturation_pressures}

\begin{table}
	\caption{Included species and their initial abundances by number}
	\label{tab:species}
	\centering
	\begin{tabular}{r c c}
		\hline\noalign{\smallskip} 
		Species & Gas phase incl. & Abundance (1/H$_2$)\\
		\hline\hline\noalign{\smallskip}
		\multicolumn{3}{l}{\textbf{Volatiles}}\\
		H$_2$O    &yes &\SI{4.516E-04}{}\\
		CO     &yes &\SI{1.501E-04}{}\\
		CO$_2$    &yes &\SI{1.465E-04}{}\\
		N$_2$     &yes &\SI{1.259E-04}{}\\
		CH$_3$OH  &yes &\SI{4.169E-05}{}\\
		H$_2$S    &yes &\SI{3.180E-05}{}\\
		CH$_4$    &yes &\SI{2.501E-05}{}\\
		NH$_3$    &yes &\SI{1.806E-05}{}\\
		C$_2$H$_2$   &yes &\SI{1.000E-07}{}\\
		\hline
		\noalign{\smallskip}
		C (in a. C)   &yes, via reactions  & \SI{3.631e-04}{}\\
		O (in sil.) &no  & \SI{2.418e-04}{}\\
		H (in sil.) &no  & \SI{1.129e-06}{}\\
		S (in sil.) &no  & \SI{6.451e-07}{}\\
		N (in sil.) &no  & \SI{0.000}{}\\
		\hline\noalign{\smallskip}
		Total C & & \SI{7.262e-04}{}\\
		Total O in ices & & \SI{9.359e-04}{}\\
		\hline
		\noalign{\smallskip}
		\multicolumn{3}{l}{\textbf{Refractories}}\\
				Fe     &no  & \SI{6.472e-05}{}\\
				Mg     &no  & \SI{7.604e-05}{}\\
				Si     &no  & \SI{7.431e-05}{}\\
				Al     &no  & \SI{6.040e-06}{}\\
				Na     &no  & \SI{4.276e-06}{}\\
				Ca     &no  & \SI{4.179e-06}{}\\
				Ni     &no  & \SI{3.557e-06}{}\\

				K      &no  & \SI{2.637e-07}{}\\
				
				others$^\dagger$ &no  & \SI{2.556e-06}{}\\

				\hline
				\noalign{\smallskip}
				\multicolumn{3}{l}{\textbf{Notes.}}\\
		\multicolumn{3}{p{\dimexpr\linewidth-5\tabcolsep\relax}}{$^\dagger$: other elements included in equilibrium chemistry procedure (Ar, Co, Cl, Cr, Cu, F, Mn, Ne, P, Ti, V, Zn).}\\
		\hline
	\end{tabular}
\end{table}

\begin{table*}
	\caption{Saturation pressure functional parameters for included species other than H$_2$O}
	\label{tab:saturation_press_parameters}
	\centering
	\begin{tabular}{r c c c c c c c}
		\hline\noalign{\smallskip} 
		Species & Temperature Range (K) & $A_0$ & $A_1$ & $A_2$ & $A_3$ & $A_4$ & $A_5$\\
		\hline\hline\noalign{\smallskip}
		CO & $14 \leq T \leq 61.55$ & \num{1.043e+01} &	\num{-7.213e+02} &	\num{-1.074e+04} &	\num{2.341e+05} &	\num{-2.392e+06} &	\num{9.478e+06} \\
		& $61.55 < T \leq 68.1$ & \num{1.025e+01} &	\num{-7.482e+02} &	\num{-5.843e+03} &	\num{3.939e+04} &	\num{0}  &	\num{0} \\
		CO$_2$ & $40 \leq T \leq 194.7$ &\num{1.476e+01} &	\num{-2.571e+03} &	\num{-7.781e+04} &	\num{4.325e+06} &	\num{-1.207e+08} &	\num{1.350e+09} \\
		& $194.7 < T \leq 216.58$ & \num{1.861e+01} &	\num{-4.154e+03} &	\num{1.041e+05}  &	\num{0} &	\num{0}  &	\num{0} \\
		CH$_4$ & $20.6 \leq T \leq 90.68$ & \num{1.051e+01} &	\num{-1.110e+03} &	\num{-4.341e+03} &	\num{1.035e+05} &	\num{-7.910e+05} &	\num{0} \\
		H$_2$S & $T\leq126.2$ & \num{1.298e+01} &	\num{-2.707e+03} &	\num{0}  &	\num{0} &	\num{0}  &	\num{0} \\
		& $126.2 < T \leq 187.57$ & \num{8.933e+00} &	\num{-7.260e+02} &	\num{-3.504e+05} &	\num{2.724e+07} &	\num{-8.582e+08} &	\num{0} \\
		N$_2$ & $10 \leq T \leq 35.61$ & \num{1.240e+01} &	\num{-8.074e+02} &	\num{-3.926e+03} &	\num{6.297e+04} &	\num{-4.633e+05} &	\num{1.325e+06} \\
		& $35.61 < T \leq 63.14$ & \num{8.514e+00} &	\num{-4.584e+02} &	\num{-1.987e+04} &	\num{4.800e+05} &	\num{-4.524e+06} &	\num{0} \\
		NH$_3$ & $15 \leq 195.41$ & \num{1.596e+01} &	\num{-3.537e+03} &	\num{-3.310e+04} &	\num{1.742e+06} &	\num{-2.995e+07} &	\num{0} \\
		CH$_3$OH & $T\leq157.36$ & \num{1.918e+01} &	\num{-5.648e+03} &	\num{0}  &	\num{0} &	\num{0}  &	\num{0} \\
		& $157.36 < T \leq 175.5$ & \num{1.706e+01} &	\num{-5.314e+03} &	\num{0}  &	\num{0} &	\num{0}  &	\num{0} \\		
		C$_2$H$_2$ & $T\leq192.3$ & \num{1.34e+01} & \num{-2.536e3} & \num{0} & \num{0} & \num{0}& \num{0}\\
		\hline
		\multicolumn{3}{l}{\textbf{References.}}\\
		\multicolumn{3}{l}{ \citet{Fray2009,Marboeuf2014} } \\
		\hline
	\end{tabular}
\end{table*}

Of central importance for a model focusing on sublimation and condensation of various species (volatiles in Table \ref{tab:species}) are at which temperature they occur. We used expressions of saturation pressure to calculate the rates (see Appendix \ref{app:subli} for alternative approaches). Here, saturation pressures of all species, except H$_2$O, are assumed to follow the functional form
\begin{equation}
	\ln P_X^{\rm S} = A_0 + \sum_{i=1}^5 \frac{A_i}{T^{i}}\,,
\end{equation}
with $A_i$ taken from \citet{Fray2009} \citep[as compiled by][]{Marboeuf2014} for different temperature ranges as given in table \ref{tab:saturation_press_parameters}.

For H$_2$O, \citet{Fray2009} recommend the expressions found by \citet{Feistel2007}
\begin{equation}
	\ln \left( \frac{P_{\rm H_{2}O}^{\rm S}}{P_{\rm t}} \right) = \frac{3}{2} \ln \left(\frac{T}{T_{\rm t}}\right) + \left( 1 - \frac{T_{\rm t}}{T} \right) \eta(T/T_{\rm t})\,,
\end{equation}
where
\begin{equation}
	\eta(T/T_{\rm t} = e_0 + \sum_{i=1}^6 e_i \left(\frac{T}{T_{\rm t}}\right)^i
\end{equation}
with polynomial prefactors $e_i$ from table \ref{tab:saturation_press_parameters_h2o}

\begin{table}
	\caption{H$_2$O saturation pressure parameters}
	\label{tab:saturation_press_parameters_h2o}
	\centering
	\begin{tabular}{r c}
		\hline\noalign{\smallskip}
		Parameter & Value \\
		\hline\hline\noalign{\smallskip}
		$e_0$ & \num{20.9969665107897} \\
		$e_1$ & \num{3.72437478271362} \\
		$e_2$ & \num{-13.9205483215524} \\
		$e_3$ & \num{29.6988765013566} \\
		$e_4$ & \num{-40.1972392635944} \\
		$e_5$ & \num{29.7880481050215} \\
		$e_6$ & \num{-9.13050963547721}\\
		\hline
		\multicolumn{2}{l}{\textbf{References.}}\\
		\multicolumn{2}{l}{ \citet{Feistel2007} } \\
		\hline
	\end{tabular}
\end{table}

\section{Tracer tracking non-equivalence to \citet{Schneider2021}}
\label{app:tracer_equiv}
Here we briefly discuss an intricacy of the tracer fluid equation \eqref{eq:gas_tracer} compared to the approach of \citet{Schneider2021}. The velocity of the total gas $v_{\rm g}$ can be obtained from the diffusive flux from Eq. \eqref{eq:gas_evo}:
\begin{equation}
	\label{eq:radial_gas_velocity}
	v_{\rm g} = \frac{3}{\Sigma_{\rm g} \sqrt{r}} \frac{d}{dr}\left( \sqrt{r}\nu\Sigma_{\rm g} \right)\,,
\end{equation}
which includes a radial derivative, turning it formally into another diffusion term. Plugging this into Eq. \eqref{eq:gas_tracer}, the overall flux of the species $X$ (i.e. the terms within the radial derivatives in Eq. \ref{eq:gas_tracer}) is then
\begin{equation}
	F_{{\rm g,Diff,}X} = - r D_{X} \Sigma_{\rm g} \frac{d}{dr} \left(\frac{\Sigma_{{\rm g, }X}}{\Sigma_{{\rm g}}}\right) - 3 r\frac{\Sigma_{{\rm g, }X}}{\Sigma_{{\rm g}}} \frac{d}{dr}\left(\nu \Sigma_{{\rm g}}\right) - \frac{3}{2} \nu \Sigma_{{\rm g, }X}\,,
\end{equation}
where the first two terms originate from concentration gradients and adjustments of the overall surface density while the last term is the steady-state accretion flux. If the diffusivity of the species was set to $D_X=3\nu$, it would be possible to write 
\begin{equation}
	F_{\rm g, Diff, X} = -3 \sqrt{r}\, \frac{d}{dr}(\sqrt{r} \nu \Sigma_{{\rm g, }X})\,,
\end{equation}
which is the expression used by \citet{Schneider2021} from analogy to the overall gas evolution equation Eq. \eqref{eq:gas_evo}. Therefore, the two approaches are equivalent up to a difference in assumed diffusivity. This observation has also been discussed in \citet{Houge2025a} and the prefactor in diffusivity is called the turbulent Schmidt number defined as the ratio of turbulent viscosity to mass diffusivity.

\section{Derivation of sublimation and condensation formula}
\label{app:subli}

Since the exact micro-physics at sublimation fronts, so-called snow- or icelines, could influence the outcome of numerical studies, we discuss here in detail the vertically integrated description of snowlines which can be used in global models of planet formation. The style of the derivations is meant to be educational and aimed at non-specialists. The literature with terminology from cometary nucleus modeling \citep[e.g.][]{Delsemme1971,Marboeuf2012} and that originating in ISM studies \citep[going back to e.g.][]{Hasegawa1992} is reviewed without claim to completeness. A particularity is that sublimation and condensation rates are sometimes formulated in terms of binding energies and in other cases in terms of saturation pressures. Thus, we start by comparing the two commonly used methods.

\subsection{Adsorption of species X onto grains}

To start, we review the condensation, freeze-out, or adsorption of particles onto solid grains (the terms are used as synonyms in this context). The formalism used by the ISM community is most intuitive as it starts with a standard collision rate. \citet{Hasegawa1992}, \citet{Walsh2010}, or \citet{Owen2020} give a rate of adsorption of molecules (in the latter reference for CO) by a single grain of size $s_{\rm d}$ as
\begin{equation}
\Gamma_{{\rm a, }X} = S_{\rm X} n_X \pi s_{\rm d}^2 v_{\rm th}
\label{eq:adsorption_grain}
\end{equation}
in number of molecules per time. Here, $S_X\simeq 1$ is a sticking coefficient, $n_X$ is the number density of the molecular species to adsorb onto the grains with radius $s_{\rm d}$. The thermal velocity
\begin{equation}
v_{\rm th} = \sqrt{\frac{8 k_B T}{\pi m_X}}
\label{eq:vth}
\end{equation}
is taken to be the expected value of the Maxwell-Boltzmann velocity distribution, where $k_B$ is Boltzmanns constants and $m_X$ is the mass of the molecule. We would like to point out that \citet{Walsh2010} (and thus \citet{Walsh2012}, and recently \citet{CevallosSoto2022}) take $v_{\rm th} = \sqrt{k_B T/m_X}$ but here we follow the prefactors used by \citet{Booth2019}. This implies that the velocity of the dust grains is negligible compared to that of the molecules. Furthermore, no turbulence-induced velocity is considered.

\begin{figure}[htbp]
	\includegraphics[width=\linewidth]{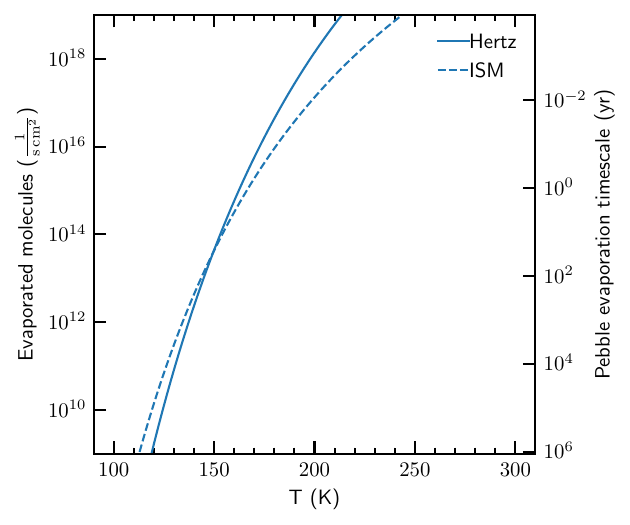}
	\caption{Comparison of the cometary and ISM approach to calculating desorption rates for water. For the cometary approach (Hertz, Eq. \ref{eq:hertz}), I use saturation pressures of \citep{Fray2009,Marboeuf2014}. For the ISM approach, Eq. \eqref{eq:ism_desorb}, the binding energy (\SI{4820}{\kelvin}) and number of sites (\SI{1.5e15}{\per\centi\meter\squared}) are taken from \citet{Hasegawa1992,Walsh2010}. We assumed a pure water layer and no re-condensation respectively vapor pressure.}\label{fig:evaprates}
\end{figure}
The final expression we require for modeling adsorption in global models need to be in units of mass per surface. For transparency, we first convert $\Gamma_{{\rm a, }X}$ to units of mass per volume by multiplying this expression by the number density of grains and the molecular mass of the species $X$ \citep{Hasegawa1992}
\begin{equation}
\dot{\rho}_{{\rm a, }X} = S_X n_X m_X \pi s_{\rm d}^2 v_{\rm th} n_d\,.
\end{equation}

For an isothermal disk with uniform dust to gas ratio (no settling of the relevant small grains), i.e. $H_{\rm d} = H_X=H$, one can then integrate vertically to derive a surface density change per time
\begin{align}
\dot{\Sigma}_X &= S_X m_ X \pi s_{\rm d}^2 v_{\rm th} \int_{-\infty}^{\infty} \frac{\rho_{\rm d}(z)}{m_{\rm d}} \frac{\rho_X(z)}{m_X} dz\\
&= S_X m_X \pi s_{\rm d}^2 v_{\rm th} \int_{-\infty}^{\infty} \frac{\rho_{{\rm mid, }X} \exp{\left(-\frac{z^2}{2H^2}\right)}}{m_{\rm d}} \frac{\rho_{\rm mid, d} \exp{\left(-\frac{z^2}{2H^2}\right)}}{m_X} dz \\
&=S_X m_X \pi s_{\rm d}^2 v_{\rm th} \frac{\rho_{{\rm mid, }X}}{m_X} \frac{\rho_{\rm mid, d}}{m_{\rm d}} \int_{-\infty}^{\infty} \exp\left(-\frac{z^2}{H^2} \right) dz\\
&= S_X \pi s_{\rm d}^2 v_{\rm th} \rho_{{\rm mid, }X} \frac{\rho_{\rm mid, d}}{m_{\rm d}} \sqrt{\pi} H\\
&= S_X \pi s_{\rm d}^2 v_{\rm th} \frac{\Sigma_X}{\sqrt{2\pi}H} \frac{\Sigma_{\rm d}}{m_{\rm d}\sqrt{2\pi}H} \sqrt{\pi} H\\
&= \frac{\sqrt{\pi}}{2 H} S_X \frac{s_{\rm d}^2}{m_{\rm d}} v_{\rm th} \Sigma_X \Sigma_{\rm d}\,,\label{eq:intres_sigmadot}
\end{align}
where we used the definitions of surface densities and vertical scale height as well as the hydrostatic balance in the disk: $\Sigma = \int_{-\infty}^{\infty} \rho(z) dz = \int_{-\infty}^{\infty} \rho_{\rm mid} \exp{- \frac{z^2}{2 H^2}} dz =  \rho_{\rm mid} \sqrt{2\pi} H$.
%	Wrong integration found sometimes
%	\begin{align}
%	\dot{\Sigma}_{\rm X} &= S_{\rm X} m_{\rm X} \pi s_{\rm d}^2 v_t \int_{-\infty}^{\infty} \frac{\rho_{\rm d}(z)}{m_{\rm d}} \frac{\rho_{\rm X}(z)}{m_{\rm X}} dz\\
%	\dot{\Sigma}_{\rm X} &!= S_{\rm X} m_{\rm X} \pi s_{\rm d}^2 v_t \int_{-\infty}^{\infty} \frac{\rho_{\rm d}(z)}{m_{\rm d}} dz  \int_{-\infty}^{\infty} \frac{\rho_{\rm X}(z)}{m_{\rm X}} dz\\
%	\dot{\Sigma}_{\rm X} &!= S_{\rm X} m_{\rm X} \pi s_{\rm d}^2 v_t \frac{\Sigma_{\rm d}}{m_{\rm d}}  \frac{\Sigma_{\rm X}}{m_{\rm X}}\\
%	 &!= S_{\rm X} \pi \frac{s_{\rm d}^2}{m_{\rm d}} \sqrt{\frac{8k_B T}{\pi m_{\rm X}}} \Sigma_{\rm d} \Sigma_{\rm X}
%	\end{align}

Using Eq. \eqref{eq:vth} for the thermal velocity $v_{\rm th}$, expression \eqref{eq:intres_sigmadot} simplifies to
\begin{equation}
\dot{\Sigma}_X = \frac{ S_X}{H} \frac{s_{\rm d}^2}{m_{\rm d}} \sqrt{\frac{2 k_B T}{m_X}} \Sigma_X \Sigma_{\rm d}\,,
\end{equation}
which has the same dependencies as Eq. 12 and 13 in \citet{Schoonenberg2017} -- also used by \citet{Hyodo2019,Hyodo2020} -- but the prefactor differs by $8/(S_X\sqrt{2})$, which might be due to different assumed relative velocities or vertical extents of the different components.

For our purposes, we introduce the mass fraction of the species X in the gaseous phase $f_X$ to write $\Sigma_X = f_X \Sigma_{\rm g}$. Furthermore, we assume spherical grains with density $\rho_{\rm d}$. Then, we get an expression which can be used in implementations
\begin{equation}
\dot{\Sigma}_X = \frac{3  S_X }{4 \pi  \rho_{\rm d} s_{\rm d} H} \sqrt{\frac{2 k_B T}{m_X}} \Sigma_X \Sigma_{\rm d}\,.
\label{eq:condens_sigma}
\end{equation}
\\
Another approach was taken by \citet{Ciesla2006,Drazkowska2017} who condense everything out in one numerical time step (assume condensation timescale is shorter than all other relevant timescales) until the disk specific pressure at the midplane $P_X = \frac{\Sigma_X k_B T }{\sqrt{2\pi} H m_X}$ has reached the equilibrium or saturation pressure $P^S_X$.

\paragraph{Equivalence to Hertz-Knudsen-Langmuir equation}
A formulation using using specific pressure of the condensing molecules is in most of physics more conventional than the above. One then finds that the adsorption rate in Eq. \eqref{eq:adsorption_grain} can be formulated per surface $A$ of a spherical grain as
\begin{equation}
\gamma_{{\rm a, }X} = \Gamma_{{\rm a, }X}/A = \frac{S_X n_X v_{\rm th}}{4} = S_X n_X \sqrt{\frac{k_B T}{2 \pi m_X}}\,.
\end{equation}
Assuming an ideal gas equation of state ($P = n k_B T$), one gets
\begin{equation}
\gamma_{\rm a, X} =  \frac{S_{\rm X} P_{\rm X}}{\sqrt{2 \pi m_{\rm X} k_B T}}\,,
\end{equation}	
which is the classical Hertz-Langmuir equation \citep{Hertz1882} also used in \citet{Burn2019} for condensation but with the addition of a sticking efficiency. In this way, we can confirm that this choice of the thermal velocity is indeed the most conventional one and the two formalisms for adsorption or condensation are in agreement.

\subsection{Thermal desorption of species X from grains}
Thermal desorption, evaporation, or sublimation (used synonymously) has similarly been formulated by two different approaches in astrophysics. The first, from literature treating cometary nuclei, uses the saturation pressure of the species \citep{Hertz1882,Delsemme1971,Lichtenegger1991,Ciesla2006,Marboeuf2012,Drazkowska2017,Burn2019}. The second approach stems from ISM studies and formulates the problem in terms of the binding energy of the molecules \citep[e.g.][]{Walsh2010}. Here, we find more significant differences than for adsorption reviewed above.

\paragraph{Cometary Approach}
Formulating the Hertz-Langmuir equation for evaporation in units of molecules that escape per surface area per second
\begin{equation}
\gamma_{{\rm d, }X} = \frac{P^S_X}{\sqrt{2 \pi m_X k_B T }}\,.
\label{eq:hertz}
\end{equation}
where $P^S_X$ is the saturation pressure of the species $X$ which are for example compiled in \citet{Fray2009}. This can be multiplied by the total surface of the dust grains $4\pi s_{\rm 0,d}^2 n_{\rm d} = 4\pi s_{\rm d}^2 \rho_{\rm V,d}/ m_{\rm d}$ and the mass of the molecular species $m_X$ to obtain a local mass-loss rate for the solids:
\begin{equation}
\dot{\rho}_X = P^S_X \sqrt{\frac{ 8 \pi m_X}{k_B T}} \frac{s_{\rm d}^2}{m_{\rm d}} \rho_{\rm V,d}(z)\,,
\end{equation}
where  $\rho_{\rm V,d}(z)$ is the mass density of dust grains in the disk (not the bulk density). The integration can be done using $\int \rho_{\rm V,d}(z) = \Sigma_{\rm d}$ to transform this to a surface density change of
\begin{equation}
\dot{\Sigma}_{\rm X} = P^S_{\rm X} \sqrt{\frac{ 8 \pi m_{\rm X}}{k_B T}} \frac{s_{\rm d}^2}{m_{\rm d}} \Sigma_{\rm d}\,.
\label{eq:eva_sigma}
\end{equation}
This equation is the same as the one  \citet{Drazkowska2017} but they use the surface density of ice instead of the one of combined dust and ice.

\begin{figure}[htbp]
	\includegraphics[width=\linewidth]{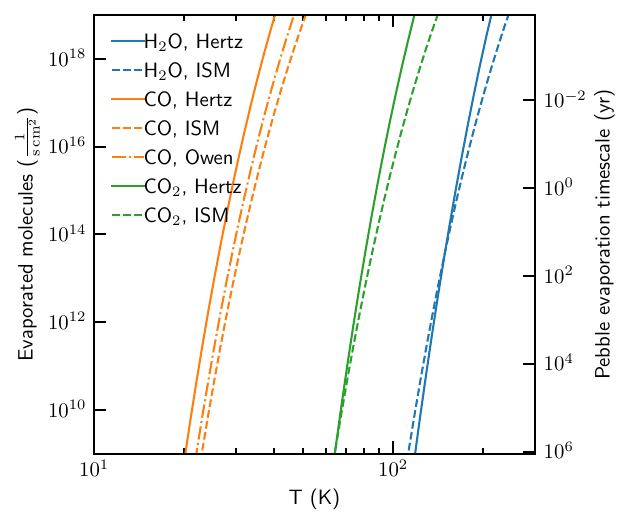}
	\caption{Comparison of the cometary and ISM approach to calculating desorption rates for different species. Binding energies are from \citet{Walsh2010} and saturation pressures from \citet{Fray2009}. As in Fig. \ref{fig:evaprates}, pure layers are assumed and number of sites is equal for all molecules. For CO, we further show the formula used by \citet{Owen2020}.}\label{fig:evaprates_multi}
\end{figure}

\paragraph{ISM Approach}
In the ISM it is common that non-thermal desorption can occur (see e.g. \citet{Walsh2010} for a more complete desorption description with tabulated parameters for 10 ices). Potentially for this reason, the term thermal desorption is used in contrast to sublimation or evaporation, although it is the same in this context. Furthermore, the microscopic definitions of binding sites per area and desorption rate is \citep{Walsh2010}
\begin{equation}
R_{\mathrm d,X} = v_{\rm i, X} \exp\left(-\frac{T_{\rm bind}}{T}\right)\,,
\end{equation}
where
\begin{equation}
v_{\rm i, X} = \sqrt{\frac{2 N_s k_B T_{\rm bind}}{\pi^2 m_{\rm X} }}\,.
\end{equation}
Then, the rate of desorption per surface is \citep{Hasegawa1992,Hollenbach2009,Walsh2010,Booth2019,Owen2020}
\begin{equation}
\gamma_{\rm d, X} = R_{\rm d,X} N_s f_{\rm s,X},
\label{eq:ism_desorb}
\end{equation}
where $N_s$ is the number of binding sites per area ($\simeq \SI{1.5e15}{\per\centi\meter}$) and $f_{\rm s,X}$ is the fraction of binding sites covered by molecules of the species $X$.

Fig. \ref{fig:evaprates} compares the two approaches for the case of water and find an agreement at around \SI{150}{\kelvin}. However, at higher or lower temperatures, orders of magnitude differences can be found. Similarly some differences can be seen in Fig. \ref{fig:evaprates_multi} also for CO and CO$_2$. We note that with an adjustment of the number of binding sites, the two formulas could be brought into agreement, which is however not reported in the literature \citep{Walsh2010,Walsh2012,Bosman2018,Booth2019,Owen2020}. Since the saturation pressure approach is less dependent on estimated values of the number of binding sites and seems to be better supported by experiments \citep{Fray2009}, We opt to use this formula.

\section{Improved approach for evaporation and condensation}
One can formulate an approach which includes the dependencies introduced in both communities. We first note that due to the vertical integration differing, a simple combination of the formulas for adsorption and desorption onto a common denominator is not possible. Nevertheless, we combine them to a solid surface density change (condensation is positive) of
\begin{equation}
\dot{\Sigma}_{\rm X} = \frac{3  S_{\rm X} }{4 \pi  \rho_{\rm d} s_{\rm d} H} \sqrt{\frac{2 k_B T}{m_{\rm X}}} \Sigma_{\rm X} \Sigma_{\rm d}  - \frac{3 P^S_{\rm X} f_{\rm s,X} \Sigma_{\rm d} }{ s_{\rm d} \rho_{\rm d} }  \sqrt{\frac{m_{\rm X}}{2 \pi k_B T}}\,,
\label{eq:dotsigma_X}
\end{equation}
where Eqs. \eqref{eq:condens_sigma} and \eqref{eq:eva_sigma} were used with bulk densities instead of dust grain masses and from the ISM community the surface fraction and sticking coefficient notation was kept.
Formulated using specific pressure $P_{\rm X}$, one can write it in a more compact fashion
\begin{equation}
\dot{\Sigma}_{\rm X} = \frac{3 \Sigma_{\rm d}}{s_{\rm d}\rho_{\rm d}} \sqrt{\frac{m_{\rm X}}{2 \pi k_B T}} \left( \frac{S_{\rm X}  P_{\rm X}}{\sqrt{2}} - f_{\rm s,X} P_{\rm X}^S \right)\,.
\end{equation}
The $\sqrt{2}$ factor originates from the vertical integration assuming $H = H_{\rm d} = H_{\rm X}$.

\paragraph{Different scale heights} If the scale heights of the dust and the molecules is not equal, one gets a more interesting integral for the adsorption of species X onto grains.
\begin{align}
\dot{\Sigma}_{\rm X} &= S_{\rm X} m_{\rm X} \pi s_{\rm d}^2 v_t \int_{-\infty}^{\infty} \frac{\rho_{\rm d}(z)}{m_{\rm d}} \frac{\rho_{\rm X}(z)}{m_{\rm X}} dz\\
\int_{-\infty}^{\infty} \frac{\rho_{\rm d}(z)}{m_{\rm d}} \frac{\rho_{\rm X}(z)}{m_{\rm X}} dz &= \frac{\rho_{\rm mid, X} \rho_{\rm mid, d}}{m_{\rm d} m_{\rm X}} \int_{-\infty}^{\infty} \exp\left( - \frac{z^2}{2 H^2_{\rm d}}\right) \exp\left( - \frac{z^2}{2 H^2_{\rm X}}\right) dz\\
&=  \frac{1}{m_{\rm d} m_{\rm X}} \frac{\Sigma_{\rm X}}{\sqrt{2\pi}H_{\rm X}} \frac{\Sigma_{\rm d}}{\sqrt{2\pi}H_{\rm d}} \sqrt{\frac{2 \pi H^2_{\rm d} H^2_{\rm X}}{H^2_{\rm d}+H^2_{\rm X}}}\\
\Rightarrow \dot{\Sigma}_{\rm X} &= S_{\rm X} \sqrt{\pi} s_{\rm d}^2 v_t \frac{ \Sigma_{\rm X} \Sigma_{\rm d}}{\sqrt{2}m_{\rm d}} \sqrt{\frac{1}{H^2_{\rm d}+H^2_{\rm X}}}
\end{align}\\

Replacing $\Sigma_{\rm X} = \frac{P_{\rm X} m_{\rm X} \sqrt{2\pi} H_{\rm X}}{k_B T}$ gives
\begin{align}
\dot{\Sigma}_{\rm X} &= S_{\rm X} \pi s_{\rm d}^2 \sqrt{\frac{8}{k_B T\pi m_{\rm X}}} \frac{ P_{\rm X} \Sigma_{\rm d} m_{\rm X} }{m_{\rm d}} \sqrt{\frac{H^2_{\rm X}}{H^2_{\rm d}+H^2_{\rm X}}}\\
\dot{\Sigma}_{\rm X} &= S_{\rm X} s_{\rm d}^2 \sqrt{\frac{8 \pi m_{\rm X}}{k_B T }} \frac{ P_{\rm X} \Sigma_{\rm d} }{m_{\rm d}} \sqrt{\frac{H^2_{\rm X}}{H^2_{\rm d}+H^2_{\rm X}}} \\
\dot{\Sigma}_{\rm X} &=  3 S_{\rm X} \sqrt{\frac{ m_{\rm X}}{2 \pi k_B T }} \frac{ P_{\rm X} \Sigma_{\rm d} }{s_{\rm d} \rho_{\rm d}} \sqrt{\frac{H^2_{\rm X}}{H^2_{\rm d}+H^2_{\rm X}}}
\end{align}
This leads to the following evaporation/condensation formula in a vertically isothermal disk for the species X with scale height $H_{\rm X}$ onto grains of size $s_{\rm d}$, surface density $\Sigma_{\rm d}$, bulk density $\rho_{\rm d}$, and scale height $H_{\rm d}$
\begin{equation}
\dot{\Sigma}_{\rm X} = \frac{3 \Sigma_{\rm d}}{s_{\rm d}\rho_{\rm d}} \sqrt{\frac{m_{\rm X}}{2 \pi k_B T}} \left( S_{\rm X}  P_{\rm X, mid} \sqrt{\frac{ H_{\rm X}^2}{H_{\rm d}^2+H_{\rm X}^2}}  - f_{\rm s,X} P_{\rm X}^S \right)\,.
\end{equation}
\paragraph{Concluding remarks} For future studies, this is a reasonable approach but caution that non-thermal desorption and grain surface reactions should in addition be considered. For multiple grain sizes the equations hold for each size bin and can be summed over for the total changes. For the surface fraction $f_{\rm s, X}$, two approaches can be taken: assuming layered grain structures, it would always be one; assuming a perfect mix, it could be approximated by the bulk volume fraction of the species compared to all ices on the grain. Sticking efficiencies $S_{\rm X}$ are of order a few tens of percent \citep{Owen2020}. Together with grain nonsphericity and porosity such uncertainties should dominate over the effect of the choice of the discussed approaches and should be varied in studies that crucially depend on the surface density profiles over icelines -- such as all pebble-trapping simulations.

\paragraph{Practical application}
\begin{equation}
\dot{\Sigma}_{\rm X} = \frac{\Sigma_{\rm d, X} \bar{v}_{d}}{H}
\end{equation}
\begin{equation}
\dot{\Sigma}_{\rm X} = \Sigma_{\rm g, X} \frac{\Omega}{10}
\end{equation}

\section{Equilibrium value}
\label{app:subli_equi_rate}
For implementation and analysis, it is key to calculate the equilibrium value of $\Sigma_{\rm X}$ or $P_{\rm X}$ equivalently. From Eq. \eqref{eq:dotsigma_X}, we get
\begin{equation}
\label{eq:subli_equi}
\Sigma_{\rm X}^{\rm eq} = \frac{2\sqrt{\pi} m_{\rm X} H f_{\rm s,X} P_{\rm X}^{\rm S}}{k_{\rm B} T S_{\rm X}}\,,
\end{equation}
which, expressed as local pressure, is equivalent to
\begin{equation}
P_{\rm X}^{\rm eq} = \frac{f_{\rm s,X}}{\sqrt{2} S_{\rm X}} P_{\rm X}^{\rm{ S}}\,.
\end{equation}
We therefore see that the equilibrium value for the specific pressure of each species is set by the saturation pressure of this species but modified by the ratio of surface coverage $f_{\rm s,X}$ to sticking efficiency $S_{\rm X}$. While classically, if both factors are equal to one, one might expect a 1-1 relation of equilibrium pressure and saturation pressure, in our application to a protoplanetary disk the results differs by the $\sqrt{2}$ factor from the integration over the vertical direction.

Considering a deviation from equilibrium, it is interesting to know the timescale at which the surface density restores equilibrium by condensation and evaporation. Let us consider a deviation from equilibrium $\Delta \Sigma_{\rm X} = \Sigma_{\rm X}-\Sigma_{\rm X}^{\rm eq}$.

Then, Eq. \eqref{eq:dotsigma_X} can be written as
\begin{equation}
\dot{\Sigma}_{\rm X} = \frac{3 S_{\rm X} \Sigma_{\rm d}}{4 \pi s_{\rm d} \rho_{\rm d} H} \sqrt{\frac{2 k_{\rm B} T}{m_{\rm X}}} \Delta \Sigma_{\rm X}\,,
\end{equation}
which implies a timescale
\begin{equation}
\tau_{\rm evp,cond} = \frac{\Delta \Sigma_{\rm X}}{\dot{\Sigma}_{\rm X}} = \frac{4 \pi s_{\rm d} \rho_{\rm d} H}{3 S_{\rm X} \Sigma_{\rm d}} \sqrt{\frac{m_{\rm X}}{2 k_{\rm B} T}}\,.
\end{equation}

\section{Aspects of the Numerical Solution}
To allow for reproducibility of our results and to investigate the effect of different numerical approaches, it is useful to introduce the general numerical approach. Our implementation uses a fully-implicit method (modified from an implementation by T. Birnstiel, private communication) to solve the evolution for the gas disk as well as for the tracer advection-diffusion equations (Sects. \ref{sec:gas_species_evo} and \ref{sec:solid_species_evo}) using first-order upwind differences (i.e. a donor-cell scheme) to conserve mass. Here, we will in detail focus on aspects which required technical development, these are the the scheme of how the solution is obtained, the choice of an appropriate timestep, and the introduction of a flux limiter for diffusion.

\subsection{Numerical scheme}
\label{sec:numerical_scheme}
For numerical stability, and since the sublimation and condensation timescales are typically either much larger or much smaller than those of the other considered processes, we split the operation of sublimation and condensation from the rest of the evolution and perform this operation between half-timestep advection-diffusion steps for each gaseous and solid species (Strang-splitting):
\begin{align*}
	1.\text{a})\qquad\Sigma^{i}_{\rm g}(t) &\underbrace{\rightarrow}_{\rm Eq. \ref{eq:gas_evo}} \Sigma'_{\rm g}(t+\Delta t/2 )\\
	1.\text{b})\qquad \Sigma^{i}_{\rm g,X}(t) &\underbrace{\rightarrow}_{\rm Eq. \ref{eq:gas_tracer}} \Sigma'_{\rm g,X}(t+\Delta t/2 )\\
	2.)\qquad T^{i}(t) &\underbrace{\rightarrow}_{\rm Eq. \ref{eq:T_update}} T'(t+\Delta t/2)\\
	3.)\qquad \Sigma^{i}_{\rm d,X}(t) &\underbrace{\rightarrow}_{\rm Eq. \ref{eq:dust_evo}} \Sigma'_{\rm d,X}(t+\Delta t/2)\\
	4.)\qquad \Sigma'_{\rm d,g,X}(t+\Delta t/2) &\underbrace{\rightarrow}_{{\rm Eq. \ref{eq:subli_decay_to_equi}}(\Delta t)} \tilde\Sigma_{\rm d,g,X}(t+\Delta t/2)\\
	5.)\qquad \tilde\Sigma_{\rm d,X}(t+\Delta t/2) &\underbrace{\rightarrow}_{\rm Eq. \ref{eq:dust_evo} } \Sigma^{i+1}_{\rm d,X}(t+\Delta t)\\
	6.\text{a})\qquad\tilde\Sigma_{\rm g}(t+\Delta t/2) &\underbrace{\rightarrow}_{\rm Eq. \ref{eq:gas_evo}} \Sigma^{i+1}_{\rm g}(t+\Delta t )\\
	6.\text{b})\qquad \tilde\Sigma_{\rm g,X}(t+\Delta t/2) &\underbrace{\rightarrow}_{\rm Eq. \ref{eq:gas_tracer}} \Sigma^{i+1}_{\rm g,X}(t+\Delta t)\\
	7.)\qquad \tilde T(t+\Delta t/2) &\underbrace{\rightarrow}_{\rm Eq. \ref{eq:T_update}} T^{i+1}(t+\Delta t)\\
\end{align*}
The order in the scheme is relevant because the temperature update depends on $\Sigma_g$ via viscous heating, the advection terms in the tracer equations (solids and gas) depend on the gas velocity, and the sublimation and condensation step depends on all tracer densities as well as sensitively on temperature. Each step labeled with a new number is using updated values (i.e. steps 1.a) and 1.b) as well as 6.a) and 6.b) are using the exact same state). Experimenting revealed this scheme with parallel updates for the gas tracers with the overall gas and sequential updates for solids and evaporation and condensation to be stable without requiring more frequent, computationally expensive temperature updates. Since the dust evolution does not affect the temperature in our set-up (constant dust content assumed for temperature), an update of the temperature after the dust evolution is not required.

\subsection{Timestep}
For the combined scheme, which is implicit in advection-diffusion but explicit in temperature and condensation/sublimation updates, it is required to choose an appropriate timestep. After initially small values, the timestep is updated for the next time iteration ($i+1$) as $dt^{i+1} = dt^i \mathrm{max}\left\{2 , \frac{ 10^{-2}}{ \Delta \Sigma_{\rm max} }\right\}$, where $\Delta \Sigma_{\rm max}$ is the maximum relative change between the last two steps at any location in the disk. To deal with very low surface densities, a floor value of \SI{0.01}{\gram\per\centi\meter\squared} is added when calculating relative differences. In addition, we require that the timestep remains smaller than $1/(2 \gamma_{{\rm evap,cond,lim,}X})$ \eqref{eq:evaprate_lim}, to resolve the used sublimation and condensation timescales. If chemisputtering is included, this extends to chemisputtering rates and those are often the most limiting criterion for the timestep. Under some circumstances, the most limiting regimes can also be the outermost disk affected by external photoevaporation (in particular after initialization) and the innermost cells of solid tracer advection-diffusion changes. The same criterion is used for all surface densities (tracer species in solid and gas phase in addition to total gas) and the minimum is used for all disk updates. In addition, we include  To avoid erroneous steps due to rapid changes in local conditions, we reject updates where the timestep would have to be adjusted to values below 10\% of the preceding value and instead repeat them with the suggested smaller timestep.

\subsection{Diffusion flux limiter}
\label{app:flux_limiter_method}
In a viscous physical disk, concentration patterns are communicated to different locations by turbulence. An estimate of the speed with which this communication takes place is $\sqrt{\alpha} c_{\rm s}$, thus the physical limit for the flux is
\begin{equation}
	F_{\rm lim} = \alpha^\beta c_s \frac{\Sigma_{\rm g, X}}{\Sigma_{\rm g}}\,,
	\label{eq:flux_limiter}
\end{equation}
with $\beta=0.5$ motivated as follows: The typical velocity of turbulent motions -- and therefore the maximal transport speed via diffusion -- is assumed to be $u = \alpha^\beta c_{\rm s}$, the length scale is therefore $L = \alpha^{1-\beta} H$ to fulfill the definition of $\alpha$ as $D = u L = \alpha  c_{\rm s} H$. In addition, the frequency with which a gas parcel oscillates due to turbulence should fulfill $\omega = u/L = \alpha^{2\beta -1} c_{\rm s}/H \leq \Omega_{\rm K}$ to not distort turbulent motions by Keplerian shear. This is always the case for a choice of $\beta = 0.5$ where the equality $\omega = \Omega_{\rm K}$ holds -- making this a convenient choice.

For numerical stability, this limit is applied to the diffusive flux at cell interfaces $F_{\rm diff}$ with a transition chosen as
\begin{equation}
	F'_{\rm diff } = F_{\rm diff} \frac{r+1}{r^2+r+1}\,,
\end{equation}
where $F'_{\rm diff}$ is the modified flux used for the update of the surface densities and
\begin{equation}
	r = \frac{1}{F_{\rm lim}} \mathrm{abs}\left\{ \frac{d}{d r}\left( D \frac{\Sigma_{{\rm d,g,}X}}{\Sigma_{{\rm g}}}\right) \right\}\,.
\end{equation}
This approach is taken for the evolution of both solid and gaseous species. It is relevant due to steep gradients arising from the steep dependency of the saturation pressure on temperature as we show in Appendix \ref{app:flux_limiter}.

\subsection{Mass conservation test}
Since we introduce with this work a new implementation of the problem, it is required to test it. We check for mass conservation of compositional species in the different phases. To simplify the task, the setup is that of the nominal disk without chemisputtering reactions and infall. In particular, we found that mass conservation is not fulfilled if the timestep is not sufficiently small to trace the sublimation and condensation at icelines. However, after limiting the maximum sublimation and condensation rate to a fraction of $\Omega_{\rm K}$, the inner edge is the zone which can show the largest relative differences between steps and thus limits the used timestep. In particular, the solids in the inner region are not conserved if the timestep is too long and mass is lost.

Given that the innermost cells do not influence the outer disk planet formation and observability, we exclude the innermost 10 cells from the disk timestep criterion. This implies, we allow for some numerical mass loss of solids in this region and therefore should test mass conservation up to a location at a distance around 20 cells where there is little influence of the inner edge. Thus, we measured solid accretion rates at the 20th cell boundary for the mass conservation test while keeping the third cell for accretion of gases. To a lesser degree, gas accretion rates onto the star suffer from the same issue. For gas accretion, we chose the third cell from the star to track accretion rates, which is the reason for the 3\% increase in overall tracked water mass proportional to water vapor accretion. We conclude that we conserve mass to a satisfying degree with percent level tracking issues at the steep inner edge. Future version of the code might revise the inner disk boundary condition which a pro whose steepness is not fully physically motivated.

\begin{figure}
	\centering
	\includegraphics[width=\linewidth,trim= 20 0 40 0, clip]{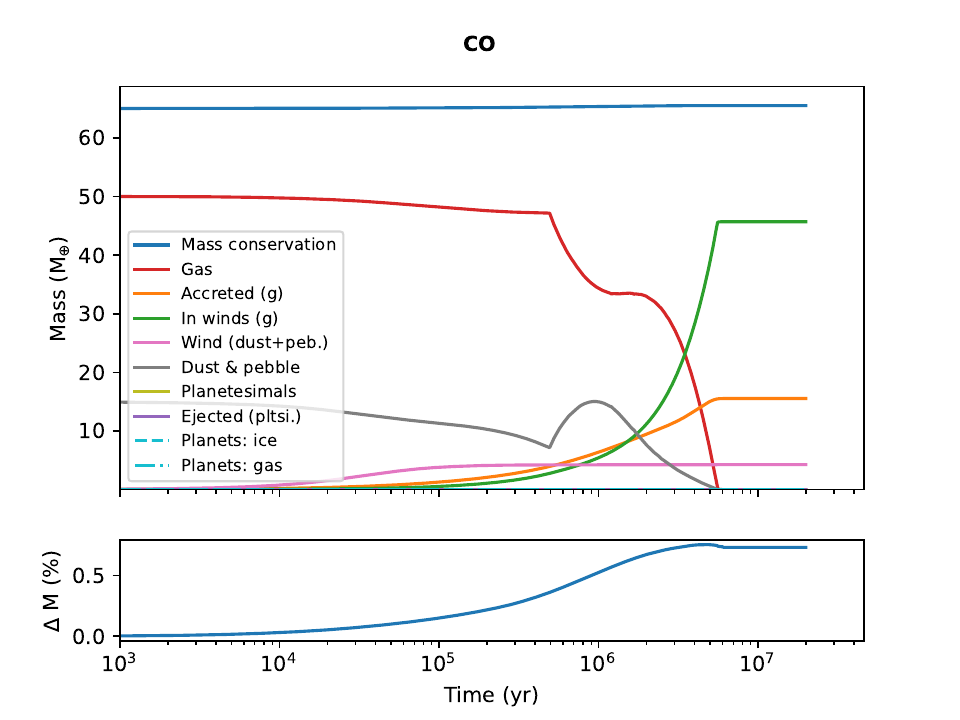}
	\caption[Mass conservation of CO.]{Mass reservoir and conservation test for CO. In the top panel, the different reservoirs are shown; in blue the sum of the other contributions. The bottom panel shows the difference in total mass compared and relative to the initial value. For CO, the iceline is distant which leads to the biggest early reservoir being the CO gas. However, the solid mass increases as the disk cools with condensation occurring in the outer disk, prominently after the stellar evolution track of \citet{Baraffe2015} leads to a decrease of the stellar luminosity after 500\,kyr.}
	\label{fig:massconservationco}
\end{figure}

\begin{figure}
	\centering
	\includegraphics[width=\linewidth,trim= 20 0 40 0, clip]{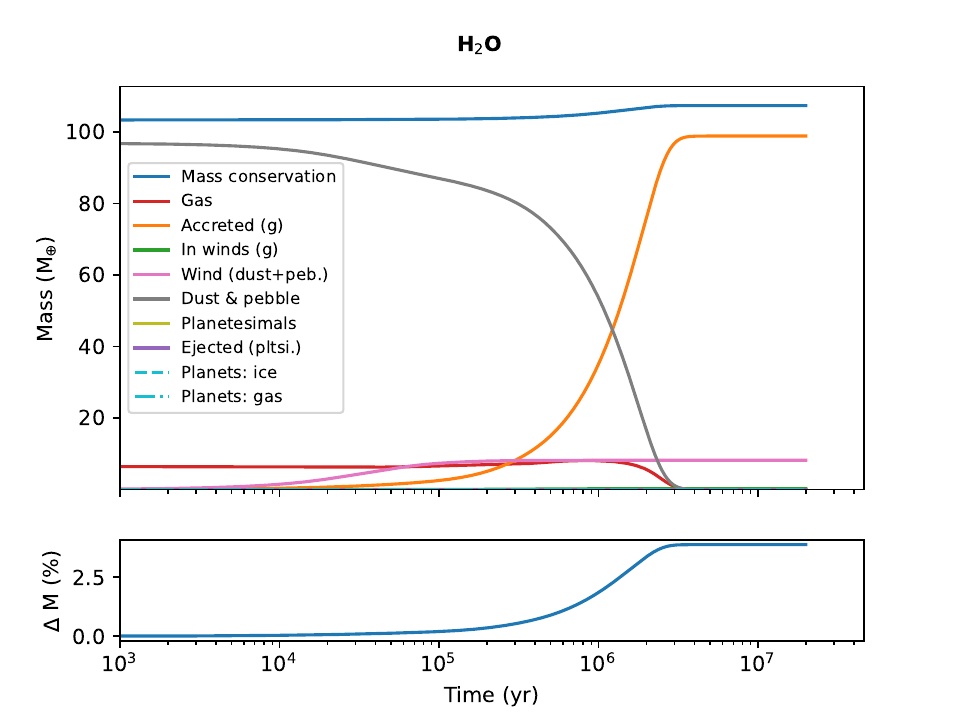}
	\caption[Mass conservation of water.]{As Fig. \ref{fig:massconservationco} but for water with an iceline located in the inner disk implying a larger solid reservoir which however also depletes on a shorter solid drift timescales instead of viscous gas accretion timescales.}
	\label{fig:massconservationh2o}
\end{figure}

\begin{figure}
	\centering
	\includegraphics[width=\linewidth,trim= 20 0 40 0, clip]{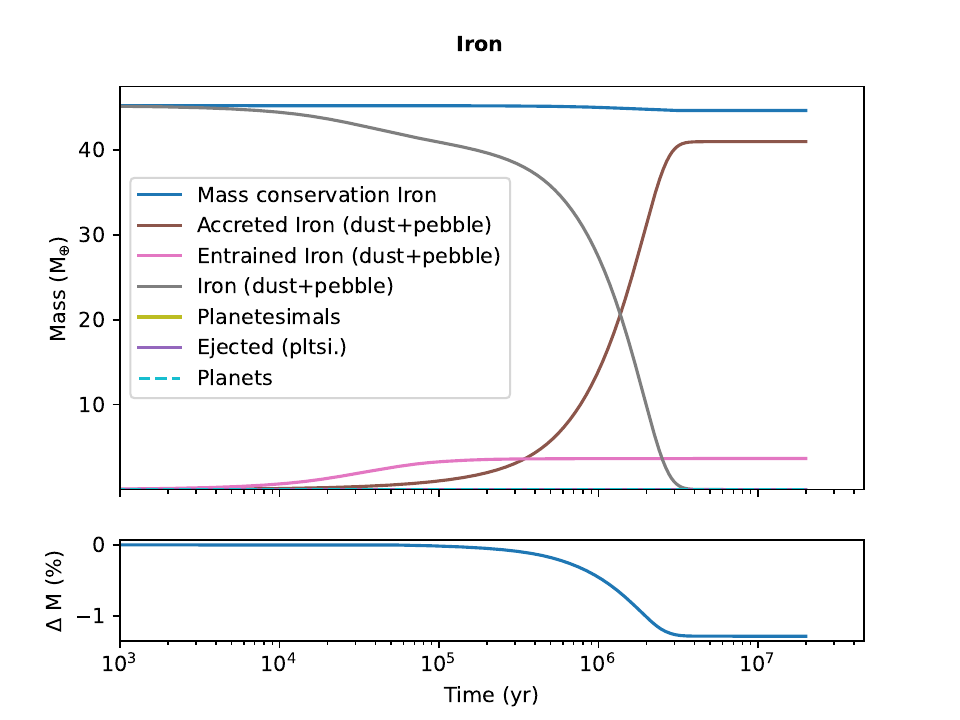}
	\caption[Mass conservation of Iron.]{As Fig. \ref{fig:massconservationco} but for the refractory iron where no sublimation is included. For refractory species, solid accretion onto the star is measured at the 20th cell, which has an influence on whether mass conservation is found to be precise (see text).}
	\label{fig:massconservationfe}
\end{figure}

\section{Icelines affected by numerical approach and limits}
\begin{figure}
    \centering
    \includegraphics[width=1\linewidth]{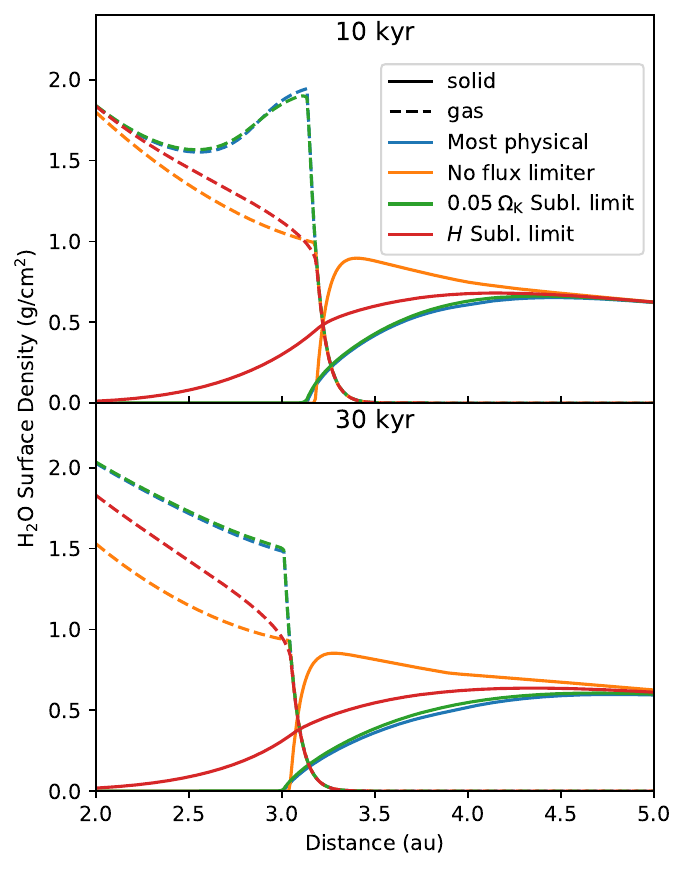}
    \caption{Surface density of water using different numerical approaches. The most physical case uses no a limit to the evaporation and condensation rates but a physically motivated limit to the maximum diffusion flux (Eq. \ref{eq:flux_limiter}). For the chosen parameters of $\alpha = \num{1e-3}$ and $v_{\rm frag} = \SI{1}{\meter\per\second}$, the flux limiter is relevant and reduces the outward gas diffusion and thus the gas surface density of all species. In the initial phase, when a first wave of released water vapor propagates inward from the iceline, a slightly smoother peak emerges if the maximum sublimation rate is limited (to $0.05\,\Omega_{\rm K}$). More iceline smoothing results if the pebble flux can at maximum be released over a gas scale height $H$ (red line).}
    \label{fig:flim_omegalim}
\end{figure}

\subsection{Impact of sublimation and condensation rate limit}
\label{app:limit_evaprate}
We need to assess the impact of a limit to the condensation and sublimation rate introduced in Sect. \ref{sec:subli}. The first option is to not include any smoothing of the sublimation and condensation rates, which comes at a large numerical cost at necessarily a better representation of realistic disks since they are not truly one dimensional objects.

The second option is to relate the sublimation rate to the pebble flux and require that the flux is transformed into vapor over a typical length scale of one scale height $H$. This option was chosen by \citet{Schneider2021}. It has a physical motivation that structures in the overall disk are typically not sharper in radial direction than a vertical scale height. However, this argument is in principle only valid for the overall gas disk which becomes otherwise unstable. For a tracer species, there is no reason to assume an instability would be triggered if it's surface density varies in a more sharp way. Practically, the implementation relating the rates to the pebble flux has some challenges if the flux is not in a quasi steady state and might even reverse due to infall or planet accretion. Furthermore, it is not clear whether condensation should then also be limited by the gas flux of the species.

The last option, which we ended up adopting for the nominal runs, is to use a limit of the maximum sublimation and condensation rates relative to some other timescale. A natural choice could be the Keplerian orbital timescale where we chose a limit of $0.05 \Omega_{\rm K}$.

As can be seen from Fig. \ref{fig:flim_omegalim}, at the water iceline, the $0.05 \Omega_{\rm K}$ limit results in a sharper transition close to the \"true\" (in a 1D disk) physical rate. It introduces less smoothing than the scale height limit while still increasing the timestep significantly to typical values of 1\,year instead of on the order of days. As expected from the smoothing effect, the scale height limit allows for even longer timesteps up to 100\,years in the later evolution of the disk (we ran these test simulations with chemisputtering reactions enabled which limit the timestep in the early evolution).

\subsection{Impact of diffusion flux limiter}
\label{app:flux_limiter}
We introduced a limit to the maximum flux over cell edges motivated by viscous transport following Eq. \ref{eq:flux_limiter}. In Fig. \ref{fig:flim_omegalim}, we explore the impact of such a limit using a comparison simulation without flux limiter (orange line) and without the reduction of the evaporation and sublimation rates discussed above. The diffusive gas flux of the species to regions outside the iceline (here shown for water but a similar behavior results for all condensing species) is strongly affected by the limit. This implies that without a reduction of the evaporation rate and without diffusion flux limiter, the diffusion of gas outside the iceline can be over-estimated. This is most relevant for the works using an advection-diffusion solver, high enough resolution, and no reduction of the evaporation rate \citep{Drazkowska2017,Hyodo2019,Schoonenberg2017}. In that case, steep gradients (i.e. the term $\frac{d}{dr} \left(\frac{\Sigma_{{\rm g,} X}}{\Sigma_{\rm g}}\right)$ in Eq. \ref{eq:gas_tracer}) in a few cells arise which yield nonphysical (i.e. even supersonic) large diffusive fluxes to neighboring cells. In contrast, Lagrangian particles should not be affected \citep{Schoonenberg2018}.

\end{document}